\documentclass[aps,prx,showpacs,twocolumn,superscriptaddress,10pt,floatfix]{revtex4-2}
\pdfpageattr {/Group << /S /Transparency /I true /CS /DeviceRGB>>}
\usepackage{graphicx}
\usepackage{subfigure}
\usepackage{amsmath}
\renewcommand{\Im}{\operatorname{Im}}

\usepackage{bm}

\usepackage{multirow}
\usepackage{booktabs}
\usepackage{hyperref}

\usepackage{newtxtext}
\usepackage[varg]{newtxmath}
\usepackage{microtype}

\usepackage{cleveref}

\hypersetup{%
	pdftitle={Dynamical freezing of electron liquids driven by strong light},%
	pdfauthor={Zhihao Lin, Haoyu Guo, Wang Yang, Zhiyuan Sun},%
	pdfpagemode={UseNone},%
	pdfstartview={FitH},%
	breaklinks=true,%
	citecolor=blue,%
	colorlinks=true,%
	linkcolor=blue,%
	urlcolor=blue
}

\newcommand{\unit}[1]{\,\mathrm{#1}}
\newcommand{\equa}[1]{Eq.~\eqref{#1}}
\newcommand{\fig}[1]{Fig.~\ref{#1}}

\newcommand{\append}[1]{Appendix~\ref{#1}}

\newcommand{\rom}[1]{\uppercase\expandafter{\romannumeral #1\relax}}

\renewcommand{\vec}{\mathbf}

\begin{document}

\title{Dynamical freezing of electron liquids
driven by strong light}

\author{Zhihao Lin}
\affiliation{Department of Physics, Tsinghua University, Beijing 100084, P. R. China}

\author{Haoyu Guo}
\email{haoyuguo@iphy.ac.cn}
\affiliation{Institute of Physics, Chinese Academy of Sciences, Beijing 100190, China}

\author{Wang Yang}
\email{wyang@nankai.edu.cn}
\affiliation{School of Physics, Nankai University, Tianjin, 300071, China}

\author{Zhiyuan Sun}
\email{zysun@tsinghua.edu.cn}
\affiliation{Department of Physics, Tsinghua University, Beijing 100084, P. R. China}
\affiliation{State Key Laboratory of Low-Dimensional Quantum Physics, Tsinghua University, Beijing 100084, China}
\affiliation{Frontier Science Center for Quantum Information, Beijing 100084, P. R. China}

\date{\today}

\begin{abstract}
The development of laser technology has enabled  driving of quantum materials with ultra strong light pulses.
We investigate the heating of electron liquids driven by the oscillating electric field of a strong light field.
The heating power is obtained non-perturbatively  in the driving field beyond the Drude regime.
We show that for two dimensional electron liquids with weak and smooth disorder, the  phenomenon of `dynamical freezing' occurs under circularly polarized light, which means that
the heating power nearly vanishes at a series of
driving field strengths.
This is because in the strong field regime, heating is dominated by the excitation of plasmons, while the effective driving strength of the relevant plasmon mode vanishes at certain light fields due to destructive interference.
We further show that the same mechanism gives rise to dynamical freezing in  Luttinger liquids and BCS superconductors.
Finally, we present concrete experimental proposals to verify this effect.
\end{abstract}

\maketitle

There has been growing interest in nonequilibrium phenomena induced by light in quantum materials~\cite{Basov2017,OkaKitamura2019,deLaTorre2021}.
In modern pump probe experiments, researchers are able to drive materials with the oscillating electric fields in ultra strong light pulses, opening the era of strong drive regime in solid state systems.
A recurring theme in periodically driven systems is that the system absorbs energy from the external drive and exhibits Floquet thermalization~\cite{Lazarides2014,DAlessioRigol2014}.
Several advances have identified mechanisms that can evade or delay thermalization under Floquet drives, including many-body localization~\cite{Ponte2015,Lazarides2015}, quantum scars~\cite{Bluvstein2021,Serbyn2021}, Hilbert-space fragmentation~\cite{Sala2020,Khemani2020}, and Floquet prethermalization at high drive frequencies~\cite{DAAbanin2015,TMori2016}.

A distinct route to avoid Floquet thermalization, dubbed ``dynamical freezing'', has been proposed and studied extensively~\cite{ADas2010,SBhattacharyya2012,AHaldar2018,AHaldar2021}.
The freezing phenomenon occurs  as strongly suppressed heating rate at special ratios of the drive amplitude and frequency and is often associated with emergent approximate symmetries~\cite{AHaldar2021,RMukherjee2026}.
Early studies of the freezing phenomenon focused primarily on spin chains  using a combination of Floquet-Magnus expansion and exact diagonalization techniques~\cite{ADas2010,SBhattacharyya2012,AHaldar2018,AHaldar2021}. Subsequent theoretical works include its extension to systems without quasiparticles~\cite{HGuo2025} and to the thermodynamic limit using tensor networks~\cite{AHaldar2024}, new perspectives using flow renormalization~\cite{RMukherjee2026}, and proposals in quantum simulators~\cite{RMukherjee2024,KLewellen2026}.
Recently, experimental signatures of dynamical freezing have been observed  in nitrogen-vacancy spin ensembles~\cite{YNLuDynamicalN2026} and Rydberg atom arrays~\cite{MSarkarHarmonic2026}.

In this work, we show that dynamical freezing could naturally occur in  canonical solid state systems in typical ultrafast experiments: electron liquids driven by a strong light field.
The underlying electrons have parabolic energy-momentum dispersion that exhibits Galilean invariance even in the presence of electron-electron interactions, so that a uniform electric field simply accelerates the center of mass, producing no heating.
Heating requires breaking of this symmetry, which arises from disorder potential induced by impurities.
Working in the center-of-mass frame of the electron liquid, one obtains a heating power to lowest order in the disorder but non-perturbative in the light field.

\begin{figure}
	\includegraphics[width=\linewidth]{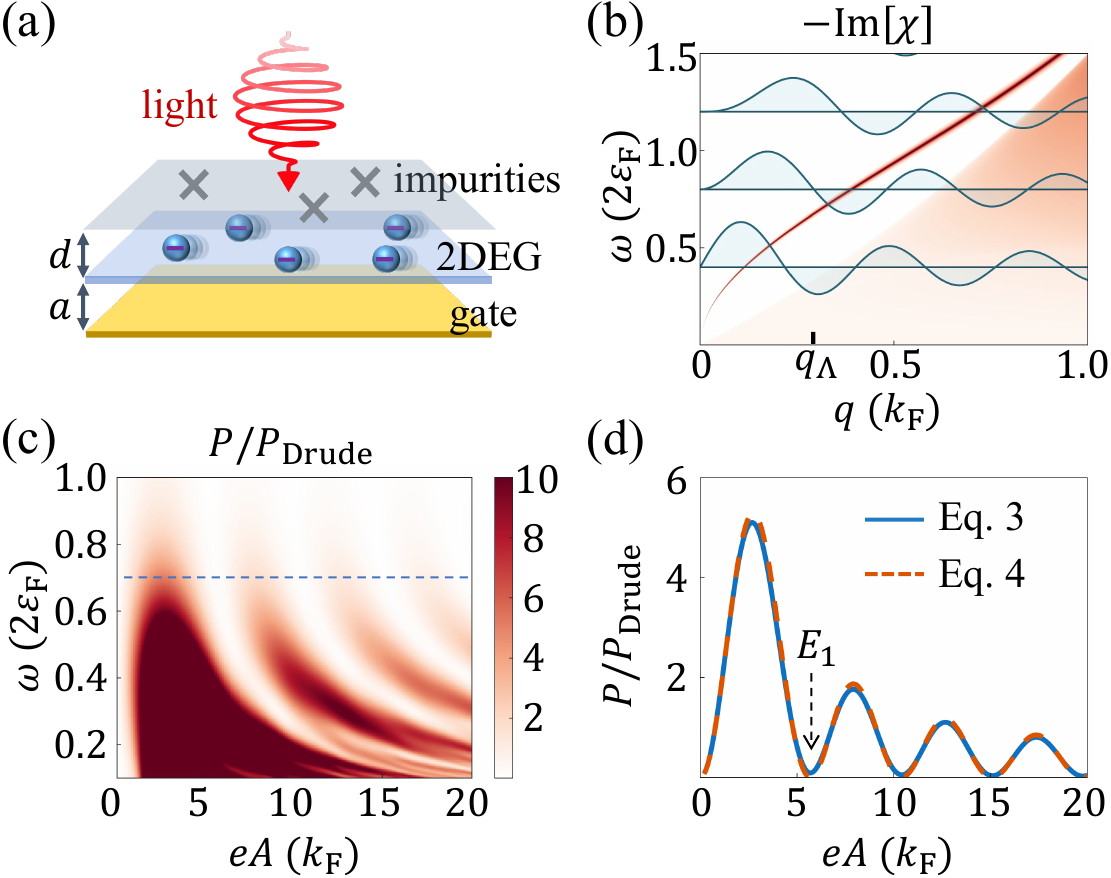}
	\caption{
		(a) Schematic of a typical 2DEG  in a semiconductor quantum well with charged impurities (dopants) lying on a separated layer.
		(b) The schematic excitation spectrum of the 2DEG.
		The blue lines are the Bessel functions $J_N$ in Eq.~\eqref{eqn:P} for $\omega=0.8\,\varepsilon_\text{F}$ and $eA=7k_\text{F}$.
		(c) The heating power  of this device under circularly polarized light computed from \equa{eqn:P}, showing periodic occurrence of dynamical  freezing as the vector potential $A$ of the light field is increased.
		It is plotted in units of $P_\text{Drude}=
		\mathrm{Re}[\sigma(\omega)] \omega^2 k_{\mathrm{F}}^2/e^2$,  the heating power at $eA=k_{\mathrm{F}}$ assuming linear Drude response.
		(d) Comparison between the full result from \equa{eqn:P} [blue solid curve, the blue line cut in (c)]
		and the first harmonic result from \equa{eqn:Plasmon_J1} (red dashed curve) at the driving frequency $\omega=1.4\,\varepsilon_{\text{F}}\approx 4.6 \unit{THz}$.
		The first freezing minimum occurs at the pump electric field  $E_1=1.7 \times 10^5 \unit{V/cm}$.
		We have set $a=800\unit{nm}$ and $d=30\unit{nm}$.
		The carrier effective mass is $m=0.063m_{\text{e}}$ and the density is $n=3.58\times 10^{11} \unit{cm}^{-2}$,  corresponding to the Fermi momentum $k_{\mathrm{F}}=1.5\times 10^6 \unit{cm}^{-1}$  and Fermi energy $\varepsilon_{\text{F}} \approx 13.6 \unit{meV}$, motivated by  typical 2DEGs in GaAs structures.
		The background dielectric is $\epsilon_{\text{s}}=12.9$ \cite{Blakemore1982}.
	}
	\label{fig:2DEG_device}
\end{figure}

For a typical two dimensional (2D) electron gas (2DEG)  experiencing  the  disorder potential of charged impurities from a remote dopant plane [\fig{fig:2DEG_device}(a)], the dominant heating in the strong field regime arises from excitation of 2D plasmons.
Interestingly,
as a circularly polarized light field is tuned to a series of values, the effective driving strength for the resonant plasmonic mode vanishes because of destructive interference, so that heating is strongly suppressed, leading to  dynamical freezing.
Higher order effects of the disorder, such as broadening of the plasmons,
prevent perfect freezing, but the strong suppression of heating remains robust.
We also show that the freezing phenomenon survives strong electronic correlations in one dimensional (1D) electron liquids.
Furthermore, because of the universality of the mechanism,
dynamical freezing could occur even in the presence of electronic order from the parent electron liquid with smooth disorder, which is demonstrated
explicitly for a superconductor.
Finally, we discuss their potential measurements in typical pump-probe experiments.

\emph{Optically driven 2DEG---}The Hamiltonian for an optically driven electron gas in the presence of a random impurity potential is
\begin{equation}
	H = \sum_k \varepsilon_{\vec{k}+e\vec{A}(t)} c_k^\dagger c_k + V_\text{ee} +
	\sum_{q} V_{\text{i}}(q)  \rho_q  ,
	\label{eqn:H}
\end{equation}
where $\varepsilon_{\vec{k}}$ is the  kinetic energy,
$\vec{A}(t)=\vec{A}\cos\omega t$ is the vector potential encoding the oscillating electric field with amplitude $E_0=\omega A$ on the 2D plane,
$V_{\text{i}}(q)$ is the momentum representation of the impurity potential,
$\rho_q =\sum_k c_{k-q}^\dagger c_k $ is the electron density at momentum $q$,
and $V_\text{ee}$ is the electron-electron interaction.
We have set the Planck constant and the speed of light to unity for notational simplicity.
In the following, we focus on the case of a parabolic band dispersion:
 $\varepsilon_{\vec{k}}=k^2/(2m)$, so that it is convenient to perform a Galilean transformation
 to the rest frame of electrons, originally used by Kramers and Henneberger~\cite{Kramers1950NonrelativisticQED, PhysRevLett.21.838, PhysRevB.32.1112,
Cao2003InterbandImpactIonization,
PhysRevLett.91.226805,
Kibis_2014, PhysRevA.104.033117,
PhysRevB.72.075345,
PhysRevB.91.155312,
PhysRevB.101.184204, PhysRevLett.91.086803, PhysRevLett.99.206805}.
It is represented as a time-dependent unitary transformation:
$
U(t) =
\exp
\left\{ -i
\left[
	\hat{\mathbf{P}} \cdot \vec{R}(t) +
	\int_{0}^{t} dt' A^2(t')
	e^2 N_{\text{e}} /(2m)
\right]
\right\}
\label{eqn:U}
$
where $\hat{\mathbf{P}}=\sum_{\vec{k}} \vec{k} c_{\vec{k}}^\dagger c_{\vec{k}}$ is the total momentum,
$\vec{R}(t)=\int_{0}^{t} dt' e \vec{A}(t')/m$ is the center-of-mass displacement of the electrons, and $N_{\text{e}}$ is the total number of electrons.
The transformed Hamiltonian becomes
\begin{align}\label{eqn:H'}
	H' = \sum_k \varepsilon_{\vec{k}} c_k^\dagger c_k + V_\text{ee}
    +
    \sum_{qN} V_{\text{i}}(q)
    J_N \left(z\right)
    e^{-iN\omega t}
   \rho_q ,
\end{align}
where $J_N$ is the Bessel function of the first kind,
$z=e \vec{A}\cdot\vec{q} /(m\omega)$ contains the driving field,
and the summation over $N$ runs over all integers.
Physically, we have transformed to the frame co-moving with the center of mass of the electrons, while the impurities are now moving in real space with the  displacement $\vec{R}(t)$.
The transformed Hamiltonian is that of a clean electron liquid disturbed by the oscillating disorder potential, whose effective strength is modulated by the  Bessel functions that contain the information of the light field.
From standard linear response theory, to lowest order in the disorder strength, the heating power is~\cite{Cao2003InterbandImpactIonization, PhysRevB.72.075345}
\begin{align}\label{eqn:P}
	P &= -2 n_\text{imp} \sum_{\vec{q}; N=1}^{\infty} N\omega
    J_N^2 \left(\frac{e\vec{A}\cdot \vec{q}}{m \omega}\right) |U_q|^2  \Im\chi(q,N\omega) ,
\end{align}
where $\chi(q,\omega)=\chi_0/(1-V_q \chi_0)$ is the density-density response function,
$\chi_0$ is the irreducible polarization function,
$V_q=(1-e^{-2aq})2\pi e^2/(\epsilon_{\text{s}}q)$ is the electron-electron interaction kernel screened by the background dielectric $\epsilon_{\text{s}}$ and by a gate at the distance $a$,
$n_\text{imp}$ is the density of the impurity defined by $\langle V_{\text{i}}(-q) V_{\text{i}}(q)  \rangle = n_\text{imp} |U_q|^2$,
and $\sum_{\vec{q}}$ should be understood as $\int d^D \vec{q}/(2\pi)^D$ in space dimension $D$.
Therefore, the total heating power is just the summation of the excitation spectrum $\Im\chi(q,N\omega)$ with excitation weights $J_N^2 \left(\frac{e\vec{A}\cdot \vec{q}}{m \omega}\right) |U_q|^2$ representing the N-photon absorption processes, as illustrated in \fig{fig:2DEG_device}(b).
Note that the heating power \equa{eqn:P} is  nonperturbative  in the driving field $A$, and is asymptotically exact in the weak disorder limit.

In the weak driving field limit [$eA k_{\mathrm{F}}/(m \omega) \ll 1$], one only needs to keep the first harmonic and expand $J_1$ to the first order in its argument.
In this regime, the power from Eq.~\eqref{eqn:P} reduces to the leading order result  $P=\mathrm{Re}[\sigma(\omega)]E_0^2/2$  that increases quadratically with the driving field, where $\mathrm{Re}[\sigma(\omega)]=ne^2 \gamma/(m\omega^2)$ is the real part of the linear optical conductivity, $n$ is the carrier density, and
$\gamma$ is the  scattering rate at the light frequency.

Counter-intuitively, after the driving field becomes stronger than a characteristic scale $A_c$, the heating power  decays~\cite{Cao2003InterbandImpactIonization}, see \append{section:app-asymptotic}.
This is because the effective drive strength $J_N \left(e \vec{A}\cdot\vec{q} /(m\omega) \right)$ compresses to the small momentum regime  at large  $A$.
Physically,  the large-amplitude shaking of the disorder potential in real space smears out its short range part.

In the following, we will focus on the case of two-dimensional electrons driven by circularly polarized light $\vec{A}=A(\hat{x}\cos \omega t + \hat{y}\sin \omega t)$ corresponding to the pump electric field amplitude $E=\omega A$, for which one just needs to change $z=e \vec{A}\cdot\vec{q} /(m\omega)$ to $z=e Aq/(m\omega)$  in \equa{eqn:P}.
In the strong-field limit, the heating power decays as $P\sim 1/A$, see Appendix~\ref{section:app-asymptotic}.
In this limit, the problem reduces to that of  a single particle moving in the presence of random impurities  and driven by the strong field.
The suppressed heating may be understood as suppressed scattering of strongly driven electrons by impurities~\cite{Kroll1973StrongFieldScattering} which is known in inverse Bremsstrahlung in plasma physics~\cite{Silin1965NonlinearPlasmaConductivity, Bethe1971InverseBremsstrahlung}.
For example, the scattering cross section of an electron of speed $v$ by a charged  ion scales as $1/v^4$~\cite{Bethe1971InverseBremsstrahlung}.
The same argument leads to the heating power  decaying as
$
P \sim (\ln A)/A
\label{eqn:asymptotic-linear3}
$ in the large field limit under linearly polarized light,
see Appendix~\ref{section:app-asymptotic}.

\emph{Plasmonic dominance and dynamical freezing---}An important situation is 2DEGs scattered by impurities from a remote plane, as in the case of dopants in typical semiconductor devices, see \fig{fig:2DEG_device}(a).
For charged impurities, the disorder potential experienced by the 2DEG is given by
$U_q= e^{-qd} 2\pi e^2/(\epsilon_{\text{s}}q)$,
where $d$ is the distance from the impurity to the 2DEG that gives the effective momentum cutoff $q_{\Lambda}=1/d$.
In this case,  the  heating power  has the asymptotic expression
$
	P \approx 2\pi n_{\text{imp}} n  e^3  \int dq e^{-2qd}/(\epsilon_{\text{s}}^2 A)
	\approx
	\pi n_{\text{imp}} n e^3/(d \epsilon_{\text{s}}^2 A)
	\,
$ in the strong field regime.

In typical experimental setups, one has $d \gg 1/k_{\mathrm{F}}$  so the characteristic range of $U_q$ is $q_{\Lambda} \ll k_{\mathrm{F}}$.
Furthermore, strong driving fields render the dynamical disorder potential effectively smoother according to \equa{eqn:H'}.
Therefore, if the driving frequency satisfies $\omega \gg v_{\mathrm{F}} q_{\Lambda}$,
the disorder potential is exponentially weak in the particle-hole continuum that locates at $q>\omega/v_{\mathrm{F}}$ in \fig{fig:2DEG_device}(b).
As a result, the heating power in the strong field regime is dominated by the excitation of plasmons, see \fig{fig:2DEG_device}(b).
The numerical results for the heating power under circularly polarized light   are shown in \fig{fig:2DEG_device}(c)(d),
where we have employed $\chi$ in Eq.~\eqref{eqn:P} at the Random Phase Approximation (RPA) level.
Surprisingly, the heating power displays periodic recurrences to almost zero values as the driving field is increased.
This indicates the occurrence of dynamical freezing where Floquet thermalization will be dramatically delayed.

The underlying mechanism is the nodes of the effective driving strength, the Bessel functions in
\equa{eqn:H'}, which are plotted in \fig{fig:2DEG_device}(b).
This effect is especially dramatic for high driving frequencies ($\omega \gtrsim \omega_{q_\Lambda}$), so that the first harmonic ($J_1$) of the drive plays the dominant role in exciting the plasmons.
The plasmons with the frequency-momentum dispersion $\omega_q$  contribute to the absorption part of the density-density response as
$
	\mathrm{Im}\,\chi(q,\omega) = -\frac{\pi nq^{2}}{2 m \omega}  \delta(\omega-\omega_q)
$.
In the long wavelength regime and without the gate, the plasmon dispersion is $\omega_q=\sqrt{2\pi q e^2 n/(\epsilon_{\text{s}} m)}$.
Therefore, the total heating power is well approximated by the contribution of the  plasmon pole  at resonance with the drive (at the momentum $q_{\text{p}}$ satisfying $\omega_{q_{\text{p}}}=\omega$ in \equa{eqn:P}):
\begin{align}\label{eqn:Plasmon_J1}
	P_1 &=  2 \pi^2 \frac{e^4}{\epsilon_{\text{s}}^2}  \frac{n_\text{imp}n}{m}
	\frac{q_{\text{p}} }{v_{\text{p}}}    e^{-2 d q_{\text{p}}}
	J_1^2 \left(\frac{eA q_{\text{p}}}{m \omega}\right)
	 \,,
\end{align}
where  $v_{\text{p}}$ is the group velocity of the plasmon at this momentum.
Apparently, whenever the driving strength meets a  node of the Bessel function at $\frac{eA_l q_{\text{p}}}{m \omega}=z_l$ where $J_1(z_l)=0$, the heating power from \equa{eqn:Plasmon_J1} vanishes,
giving rise to freezing minima at the fields $A_l=z_l 2\pi e n /(\epsilon_{\text{s}} \omega)$.
The corresponding driving electric field  is independent of frequency: $E_l=z_l 2\pi e n/\epsilon_{\text{s}} \sim e/(\lambda^2_{\text{F}}\epsilon_{\text{s}})$.
This field is at the order of the electric field an electron generates on its adjacent electron a Fermi wavelength ($\lambda_{\text{F}}$) away.
From Eqs.~\eqref{eqn:P} and \eqref{eqn:Plasmon_J1},
the  heating from higher harmonics of the driving field [$J_{N>1}$ terms in \equa{eqn:P}] is exponentially suppressed by the relative factor $e^{-2 (N^2-1) d q_{\text{p}}}$, which is tiny for a high driving frequency satisfying  $q_{\text{p}}  \gg 1/d$.
Similarly, the contribution from the particle-hole continuum is suppressed by  $e^{-2 d (\omega/v_F-q_{\text{p}})} \ll 1$.
\fig{fig:2DEG_device}(d) shows the excellent agreement between \equa{eqn:Plasmon_J1} and the  numerical result from \equa{eqn:P}.

The freezing minima could be simply understood as destructive interference of plasmonic emission from a single impurity under circular motion, see \append{appendix:destructive_interference}.
Considering a location far from the impurity, the wave amplitude there has contributions from different segments on the circular orbit of the impurity with different phase factors.
For certain cycling radii, the phase factors sum to zero, meaning complete destructive interference in the plasmon emission and manifesting as nodes of the Bessel function in \equa{eqn:Plasmon_J1}.
This is a generic wave phenomenon, which should also occur for a circularly moving object floating on the surface of water.

We now discuss whether the dynamical freezing survives beyond the weak disorder limit.
For moderate disorder strength, one may  perform a re-summation to obtain a nonperturbative result  of the disorder strength in  \equa{eqn:H'}.
The simplest approach is to use a self-consistent Born approximation for the electronic self-energy contributed by the static disorder scattering terms ($J_0$ terms in \equa{eqn:H'}), which renders a scattering rate for electrons.
Together with the corresponding vertex correction related by the Ward identity,
it leads to a broadening
$\Gamma$
for the plasmon,
see \append{section:app-broadening}.
This causes a nonzero residual heating power $P(A_l)$ at the $l$-th freezing point in \fig{fig:2DEG_device}(c,d), which is small for high quality factors, i.e., $\Gamma/\omega \ll 1$.
As an estimate, the residual heating power at the freezing point $z_l$ is simply an average of $J_1^2 \left(z_l\right)$ around this point over a narrow Lorentzian function with width $\delta z \sim \Gamma/\omega$.
It renders $P(A_l)/P_0 \sim l\Gamma/\omega$ where $P_0$ is the peak heating power of \equa{eqn:Plasmon_J1} adjacent to this freezing point in \fig{fig:2DEG_device}(d).
Therefore, as long as the plasmon is well defined ($\Gamma/\omega\ll 1$), the freezing minima will be apparent.
Note that in high-quality GaAs devices, the typical plasmonic broadening is  $\Gamma=0.01 \sim 0.1 \unit{meV}$~\cite{Kukushkin2003,Khisameeva2025}, making the relative broadening a rather small number: $\Gamma/\omega=1/2000 \sim 1/200$  for the driving frequency in
\fig{fig:2DEG_device}(d).

In \append{appendix:higher_order}, we calculated the heating power to fourth order in the disorder strength, which shows negligible corrections to the lowest order result [\equa{eqn:P}] for $k_{\mathrm{F}} l = 768$, where $l$ is the electronic mean free path on the Fermi surface.
The freezing minima are almost perfectly preserved.
Further, we performed  simulations of the driven electrons in \append{app:TDH} within the time-dependent Hartree approximation to obtain the heating power that is numerically exact in the disorder strength.
The result shows that the freezing minima are well preserved for $k_{\mathrm{F}} l>500$, which covers the value ($k_{\mathrm{F}} l \approx 2000$) in \fig{fig:2DEG_device}.

We have made use of RPA  for $\chi$ in \equa{eqn:P}, which
neglects the  electron-electron interaction effects in the polarization function $\chi_0$.
The  interaction corrections are  controlled by the expansion parameter $r_s= \sqrt{2} e^2/(\epsilon_s \hbar v_{\mathrm{F}})$.
For a large $r_s$, the interaction effects on the low energy excitation continuum can be well accounted for by Landau Fermi  liquid parameters such as a renormalized Fermi velocity~\cite{Abrikosov1988Fundamentals}, while the plasmonic dispersion is barely changed due to the protection of Galilean invariance underlying the f-sum rule~\cite{Mahan2000,Coleman.2015,Giuliani.2005}.
Nevertheless, for the dynamical freezing to occur, the light frequency needs to be lower than $\omega_c$, beyond which the plasmon merges with the excitation continuum and is no longer well defined.
Within RPA, $\omega_c$ crosses over from $2^{5/3} r_s^{2/3} \varepsilon_{\mathrm{F}}$
for small $r_s$ to $\sqrt{2} r_s \varepsilon_{\mathrm{F}}$ for large $r_s$.
For the parameters used in \fig{fig:2DEG_device}, one has $r_s = 0.87$ and $\omega_c = 2.7 \varepsilon_{\mathrm{F}}$.

To summarize, with the plasmonic broadening correction, \equa{eqn:Plasmon_J1} is an excellent (maybe asymptotically exact) approximation  to the heating power if the light frequency satisfies $\Gamma,\omega_{q_\Lambda} \ll \omega \ll \omega_c$.
For a large setback distance ($1/d \ll k_{\mathrm{F}}$), this is a broad frequency window.

\begin{figure}
	\centering
	\includegraphics[width=\linewidth]{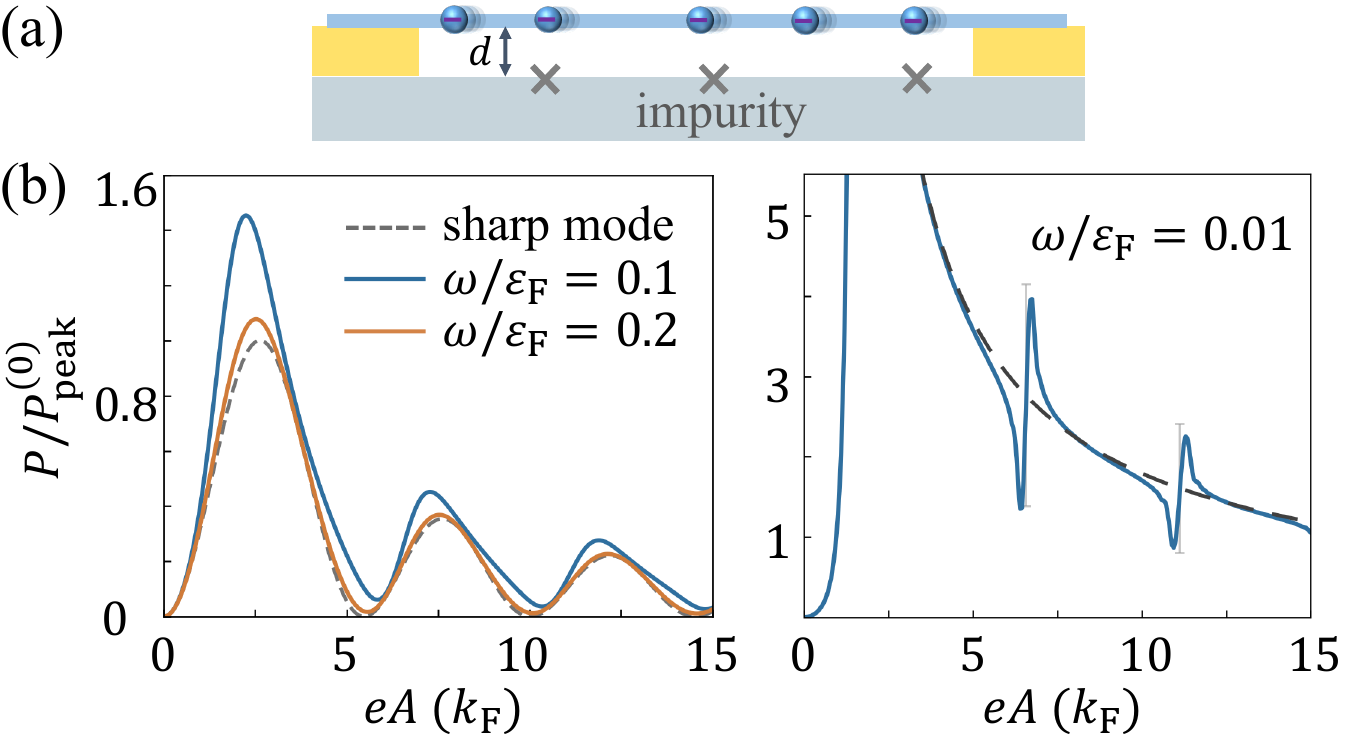}
	\caption{
		(a) Schematic of a Luttinger liquid formed by a 1D conducting channel. The disorder potential comes from remote Coulomb impurities.
		(b)
		Left: Heating power of the 1D electron liquid under an oscillating electric field (either from incident light or from the ac voltage applied through the leads) as a function of the field strength, displaying dynamical freezing minima.
		Solid curves are from \equa{eqn:P} for two different light frequencies.
		The dashed curve (sharp mode) is the $N=1$ term in \equa{eqn:P_1D}.
		The power is normalized to $P_\text{peak}^{(0)}$, that at the first peak  of the `sharp mode' curve.
		The right panel is the same  but for a low-frequency drive.
		The dashed curve marks the smooth background $\bar{P}$.
		The vertical bar is the analytically estimated height of the jump.
		The distance from the impurity layer  is $d =20/k_\text{F}$ and the Luttinger parameter is $K=0.7$.
		For the typical Fermi momentum and  energy in \fig{fig:2DEG_device} and at the driving frequency of $\omega=0.1 \varepsilon_{\mathrm{F}}$,
		the first freezing minimum occurs at the pump electric field  $E_1=1.1 \times 10^4 \unit{V/cm}$.
	}
	\label{fig:Luttinger}
\end{figure}

\emph{Dynamical freezing in a Luttinger liquid---}We now proceed to show that dynamical freezing survives strong electronic correlations in one dimensional (1D) electron liquids, as shown by the device in \fig{fig:Luttinger}(a).
There the relevant low energy excitations are 1D plasmons described by the  Luttinger liquid Hamiltonian~\cite{giamarchi2004quantum}:
\begin{align}\label{eqn:Luttinger_H}
    H&=   \int dx \left\{
   \frac{u}{2\pi} \left[K (\nabla \theta)^{2} + \frac{1}{K} (\nabla \phi)^{2}
    \right]
    + h_3
    \right\} ,
    \notag \\
    h_3 &= \frac{2\pi^{2}}{3m}   \left(\rho_\text{R}^{3} + \rho_\text{L}^{3} \right) ,
\end{align}
where $\phi$ and $\theta$ are the standard bosonic fields for the low energy fluctuations.
Specifically, 	$\phi$ means the displacement  of the local electron, so that its gradient is the density fluctuation:
$\nabla \phi(x) = -\pi   \rho(x)$ where $ \rho(x)= \rho_\text{R}(x) + \rho_\text{L}(x)$ and
$\rho_{\text{L}/\text{R}}$ is the density of left/right moving carriers.
$\nabla \theta(x) = \pi \left[ \rho_\text{R}(x) - \rho_\text{L}(x) \right]$ has the meaning of the current, thus playing the role of generalized momentum conjugate to $\phi$.
\equa{eqn:Luttinger_H} is the bosonized low energy effective Hamiltonian for 1D electrons  described by \equa{eqn:H}.

The plasmon has linear dispersion with the  speed  $u=v_{\mathrm{F}}/K$, where $v_{\mathrm{F}}$ is the bare Fermi velocity  and $K$ is the Luttinger parameter that encodes the effects of electron-electron interactions.
Therefore, the low energy density-density response is contributed simply by the plasmons: $\mathrm{Im}\,\chi(q,\omega)=-K|q|\delta(\omega-u|q|)$~\cite{giamarchi2004quantum} for $\omega>0$.
Substituting this response into \equa{eqn:P} yields the heating  power of the Luttinger liquid under an oscillating electric field:
\begin{equation}\label{eqn:P_1D}
P^{(0)}=\frac{2K}{\pi}\sum_{N\geq1}
 q_N^2 |V_{\rm i}(q_N)|^2 J_N^2(N \alpha),
\quad
\alpha=\frac{eA}{mu}.
\end{equation}
Here the $J_N$ term comes from excitation of the plasmon at frequency $N\omega$ and the corresponding momentum $q_N\equiv N\omega/u$.
We consider charged impurities at the distance $d \gg 1/k_{\mathrm{F}}$ from the wire shown in \fig{fig:Luttinger}(a), so that the disorder potential is $|V_{\rm i}(q)|^2=n_{\rm imp}|2e^2K_0(|q|d)|^2$ where $K_0$ is the modified Bessel function of the second kind.
The heating power from \equa{eqn:P} for moderately high frequencies is plotted as the solid curves in the left panel of \fig{fig:Luttinger}(b), which show clear  freezing minima.
This is because  the harmonics at $q_{N\geq 2}$ are beyond the momentum cutoff of the smooth disorder, so that the first  term in  \equa{eqn:P_1D} dominates and $P^{(0)} \propto J^2_1(\alpha)$, displaying freezing minima at the driving fields $A_n$ corresponding to the nodes of this Bessel function.

Broadening of the plasmons leads  to nonzero residual heating power at these minima.
The intrinsic broadening arises from the $h_3$ term in \equa{eqn:Luttinger_H}, an effective plasmon-plasmon interaction term that originates from the curvature of the underlying parabolic electron band.
Indeed, in the non-interacting limit, one observes directly that a parabolic band leads to an energy spread of $q^2/m$ for particle-hole excitations.
Interaction shifts the particle-hole excitations to the  plasmon  and renormalizes the broadening to $q^2/m_*$ where $m_*/m=4\sqrt{ K }/(K^{2}+3)$ is the effective curvature mass~\cite{Glazman.2006, Glazman.2012}, see Appendix~\ref{section:app-1d-bosonization}.
The residual heating power at the first freezing minimum ($A_1$)  is given by
integrating $J_1^2(\frac{eA_1q}{m\omega})$  over a momentum interval of width $\Delta q\simeq q_1^2/(m_*u)$ around its first zero.
For $ u/d  \ll \omega  \ll m_*u^2$, it yields
\begin{equation}\label{eqn:PA1}
P(A_1) \approx
 0.59\left(\frac{\omega}{m_*u^2}\right)^2 P_{\rm peak}^{(0)} ,
\end{equation}
where $P_{\rm peak}^{(0)}$ is the power at the first peak in the sharp-mode limit.
Note that the solid curves in  Fig.~\ref{fig:Luttinger}(b, left) are from \equa{eqn:P} and already include the plasmonic broadening.

If the driving frequency is low, $\omega \ll u/d$, the freezing phenomenon disappears because multiple harmonics are within the momentum cutoff of the disorder potential and would all contribute to the heating power in \equa{eqn:P_1D}.
In the strong field regime ($\alpha \gg 1$) after reasonable approximations, the summation in \equa{eqn:P_1D} can be done analytically to yield the heating power
\begin{align}\label{eqn:P_jump}
	P^{(0)} &\approx \frac{2K}{\pi}  \frac{m u n_{\text{imp}}e^{4} }{eAd^2}   \left( 1 - \frac{\lambda\sin(2\alpha)}{4\cos^{2}(\alpha)+\lambda^{2}} \right),
\end{align}
where $\lambda=2d\omega/u$.
Remarkably, the power exhibits sharp jumps at $\alpha=(j+1/2)\pi$ for integer $j$, as shown by the numerically exact results from \equa{eqn:P} in the right panel of Fig.~\ref{fig:Luttinger}(b).
This is because  for the driving field around these values [$\alpha=(j+1/2)\pi +\delta$], the high harmonics $J_N^2(N \alpha) \sim \frac{1}{N\alpha} \cos^{2}\left( N \delta - \frac{\pi}{4} \right)$ in  \equa{eqn:P_1D} nearly align at their maximum slopes in $\alpha$, whose infinite summation results in a jump.
From \equa{eqn:P_jump}, the power jumps  universally from $P_\text{loc}/2$ at $\delta=-\lambda/2$  to $3P_\text{loc}/2$ at $\delta=\lambda/2$, which is very sharp  at low driving frequencies.
Further, the smooth background of the power can be obtained as
$
\bar{P} \approx 4K m u n_{\text{imp}}e^{4}/(\pi^{2} eAd^2)
$ that decays as $1/A$, see \append{section:app-1d-bosonization}.

\begin{figure}[!t]
	\includegraphics[width=\linewidth]{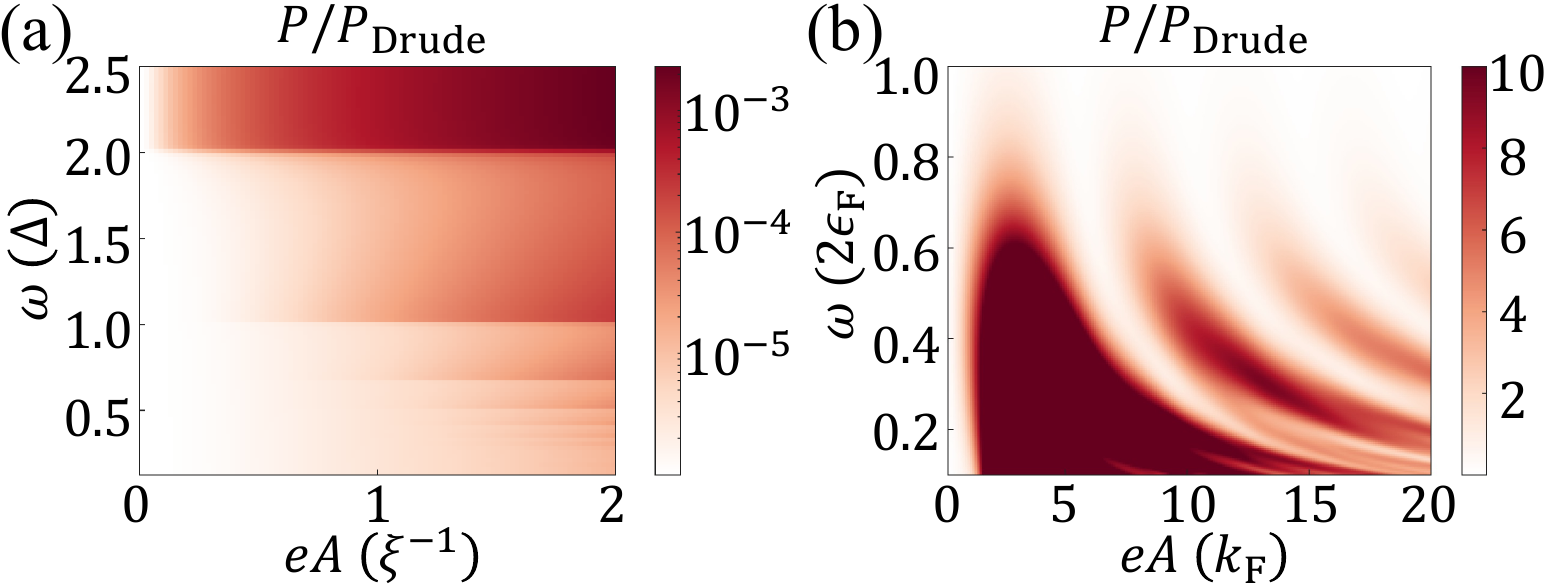}
	\caption{
		Nonperturbative heating power of a (2D or thin film, zero temperature) BCS superconductor  with remote impurities [same as \fig{fig:2DEG_device}(a)] driven by circularly polarized light.
		Panel (a) shows  the low frequency and low field ($eA\lesssim \xi^{-1} = \Delta/v_{\text{F}}$) regime.
		The sub-gap steps are from the multi-photon absorption processes across the gap~\cite{VMGenkinMultiphononSPJ1976,VMGenkinMultiphotonSJLTP1976,HGuoFloquet2026,MKishmar2025}.
		Panel (b) shows the high frequency and high field ($eA \gtrsim k_{\text{F}}$) regime where freezing `stripes' show up.
		The superconducting gap is $\Delta=\varepsilon_{\text{F}}/25$, while
		the other parameters and $P_\text{Drude}$ are the same as those in Fig.~\ref{fig:2DEG_device}.
		For these parameters,
		$eA=\xi^{-1}$ and $\omega=\Delta$ correspond to the pump electric field of $E=16 \unit{V/cm}$,
		while $eA=k_{\mathrm{F}}$ and $\omega=\varepsilon_\text{F}$ correspond to $E=2.0\times 10^4 \unit{V/cm}$.
	}
	\label{fig:bcs}
\end{figure}

\emph{Discussion and experiments---}It is now clear that dynamical freezing relies on two conditions: the underlying electrons have parabolic band dispersion; the disorder is smooth and weak.
These  factors ensure that in 1D and 2D, the long wavelength excitation in the density channel is dominated by the plasmon, and a frequency window $(\omega_{q_\Lambda},\, \omega_c)$ exists for dynamical freezing.
Therefore, it is a generic phenomenon that extends to other electronic systems, such as 2D superconductors, Wigner crystals, charge/spin density waves and nematic metals, given that they satisfy these  conditions.
To demonstrate this point, in \fig{fig:bcs}, we plot the heating power after replacing the 2DEG in \fig{fig:2DEG_device} by an  s-wave BCS superconductor with the quasi-particle gap $\Delta$.
In \equa{eqn:P}, one simply replaces the polarization function $\chi_0$ by that of the superconductor
which includes the effects of the quasi-particle gap and the phase mode contribution~\cite{Schrieffer1964TheorySuperconductivity,sunCollectiveModesTerahertz2020}.
For $\omega \gg 2\Delta$,  \fig{fig:bcs}(b)  shows that the same freezing phenomenon occurs, which is almost indistinguishable from  the  Fermi liquid state in \fig{fig:2DEG_device}(c).
Finally, we note that dynamical freezing is not limited to impurity-induced heating, but also exists for interaction-induced heating in  electron-hole bilayers, see \append{section:app-bilayer}.

To verify  the dynamical freezing effect, one may perform an ultrafast experiment on the device in \fig{fig:2DEG_device}(a), where a circularly polarized multi-cycle pump pulse should be used to drive the 2DEG.
The heating is converted  to the transient rise of electronic temperature, which could be measured by  a subsequent probe such as optical reflectivity,
or photoemission spectroscopy that directly reads the carrier occupations.
In near term table-top experiments, strong THz pulses may not have very long plateaus containing many oscillating cycles of electric field~\cite{Yang.2026_terahertz}.
In that case, the heating from the ramping on/off side of the pump pulse cannot be neglected.
By comparing pulses with different plateau durations, the heating power during the  plateau [\fig{fig:2DEG_device}(c)(d)] could be extracted, see \append{section:app-pulse}.
Further, phonon induced heating contributes a smooth background, see \append{section:app-phonon}.
Experimentally, one could compare  devices with different setback distances $d$ to subtract the common phonon contribution and recover the impurity induced freezing minima.
In addition, it may be possible to use near field probes to directly image the freezing of plasmonic emission around an antenna that plays the role of an impurity~\cite{Basov2016Polaritons,Low2017Polaritons}.

For the  quantum wire in \fig{fig:Luttinger}, it is also possible to use ac voltage applied by leads to drive the Luttinger liquid, while the heating power  could be measured by the ac current or by noise thermometry.
Because electrical ac sources are typically below $1 \unit{THz}$ in frequency, the disorder should be weak so that the Drude scattering rate is well below this value~\cite{Yacoby1996Nonuniversal,dePicciotto2001FourTerminal}.

\section*{Acknowledgments}
This work is supported by the National Natural Science Foundation of China (Grants No. 12421004 and No. 12374291) and Beijing Natural Science Foundation (Z240005 and No. QY25009).
We thank L. Yang for helpful discussions.

\emph{AI Use Disclosure---}Artificial intelligence (AI) tools were used to assist with literature searches and the development of code for part of the numerical calculations. All analytical results were derived by the authors. The manuscript was written by the authors, with AI assistance limited to making suggestions for minor language revisions. The authors take full responsibility for the content of this work.

\bibliography{ref}

@article{Low2017Polaritons,
	author  = {Low, T. and Chaves, A. and Caldwell, J. D. and
	Kumar, A. and Fang, N. X. and Avouris, P. and
	Heinz, T. F. and Guinea, F. and Martin-Moreno, L. and
	Koppens, F.},
	title   = {Polaritons in layered two-dimensional materials},
	journal = {Nat. Mater.},
	volume  = {16},
	pages   = {182--194},
	year    = {2017},
	doi     = {10.1038/nmat4792}
}

@article{Basov2016Polaritons,
	author  = {Basov, D. N. and Fogler, M. M. and {Garc{\'i}a de Abajo}, F. J.},
	title   = {Polaritons in {van der Waals} materials},
	journal = {Science},
	volume  = {354},
	pages   = {aag1992},
	year    = {2016},
	doi     = {10.1126/science.aag1992}
}

@article{Yang.2026_terahertz,
	title = {Terahertz frequency upconversion by coherently driving charge dynamics in a high-mobility {InSb} film},
	author = {Peng, Pai and Pan, Mingxiang and Liu, Jiuming and Yang, Yi and Wang, Lei and Lin, Hao and Hu, Zehao and Luo, Jianlin and Dong, Tao and Kou, Xufeng and Wang, Xinbo and Huang, Huaqing and Yang, Luyi},
	journal = {Phys. Rev. Lett.},
	pages = {},
	year = {2026},
	month = {Dec},
	publisher = {American Physical Society},
	doi = {10.1103/dft7-29h2},
	url = {https://link.aps.org/doi/10.1103/dft7-29h2}
}

@article{Destefani2005,
	author  = {Destefani, C. F. and Ulloa, Sergio E.},
	title   = {Oscillatory spin relaxation rates in quantum dots},
	journal = {Phys. Rev. B},
	volume  = {72},
	number  = {11},
	pages   = {115326},
	year    = {2005},
	doi     = {10.1103/PhysRevB.72.115326}
}

@book{Schrieffer1964TheorySuperconductivity,
  author    = {Schrieffer, J. R.},
  title     = {Theory of Superconductivity},
  publisher = {W. A. Benjamin},
  address   = {New York},
  year      = {1964},
  series    = {Frontiers in Physics},
  volume    = {20}
}

@misc{huang2026floquetpolaritonsopticallydriven,
	title={Floquet polaritons in optically driven materials}, 
	author={Tsan Huang and Teng Xiao and Jiahua Duan and Haoliang Qian and Zhiyuan Sun},
	year={2026},
	eprint={2607.05857},
	archivePrefix={arXiv},
	primaryClass={cond-mat.mes-hall},
	url={https://arxiv.org/abs/2607.05857}, 
}

@article{Khisameeva2025,
	author  = {Khisameeva, A. R. and Shuvaev, A. and
	Zabolotnykh, A. A. and Astrakhantseva, A. S. and
	Khudaiberdiev, D. A. and Pimenov, A. and
	Kukushkin, I. V. and Muravev, V. M.},
	title   = {Spectrum of plasma excitations in a plasmonic
	crystal fabricated in an {AlGaAs/GaAs}
	heterostructure},
	journal = {Phys. Rev. Research},
	volume  = {7},
	pages   = {033224},
	year    = {2025},
	doi     = {10.1103/3gnt-w1zj}
}

@article{Kukushkin2003,
	author  = {Kukushkin, I. V. and Smet, J. H. and
	Mikhailov, S. A. and Kulakovskii, D. V. and
	von Klitzing, K. and Wegscheider, W.},
	title   = {Observation of Retardation Effects in the
	Spectrum of Two-Dimensional Plasmons},
	journal = {Phys. Rev. Lett.},
	volume  = {90},
	pages   = {156801},
	year    = {2003},
	doi     = {10.1103/PhysRevLett.90.156801}
}

@article{Mermin1970,
	author  = {Mermin, N. D.},
	title   = {Lindhard Dielectric Function in the
	Relaxation-Time Approximation},
	journal = {Phys. Rev. B},
	volume  = {1},
	pages   = {2362--2363},
	year    = {1970},
	doi     = {10.1103/PhysRevB.1.2362}
}

@article{Ni2018,
	author  = {Ni, G. X. and McLeod, A. S. and Sun, Z. and
	Wang, L. and Xiong, L. and Post, K. W. and
	Sunku, S. S. and Jiang, B.-Y. and Hone, J. and
	Dean, C. R. and Fogler, M. M. and Basov, D. N.},
	title   = {Fundamental limits to graphene plasmonics},
	journal = {Nature},
	volume  = {557},
	pages   = {530--533},
	year    = {2018},
	doi     = {10.1038/s41586-018-0136-9}
}

@article{Glazman.2006,
	title = {Dynamic Response of One-Dimensional Interacting Fermions},
	author = {Pustilnik, M. and Khodas, M. and Kamenev, A. and Glazman, L. I.},
	journal = {Phys. Rev. Lett.},
	volume = {96},
	issue = {19},
	pages = {196405},
	numpages = {4},
	year = {2006},
	month = {May},
	publisher = {American Physical Society},
	doi = {10.1103/PhysRevLett.96.196405},
	url = {https://link.aps.org/doi/10.1103/PhysRevLett.96.196405}
}

@article{Glazman.2012,
	title = {One-dimensional quantum liquids: Beyond the {Luttinger} liquid paradigm},
	author = {Imambekov, Adilet and Schmidt, Thomas L. and Glazman, Leonid I.},
	journal = {Rev. Mod. Phys.},
	volume = {84},
	issue = {3},
	pages = {1253--1306},
	year = {2012},
	month = {Sep},
	publisher = {American Physical Society},
	doi = {10.1103/RevModPhys.84.1253},
	url = {https://link.aps.org/doi/10.1103/RevModPhys.84.1253}
}

@book{Giuliani.2005,
	author        = "Giuliani, Gabriele F and Vignale, Giovanni",
	title         = {Quantum theory of the electron liquid},
	publisher     = "Cambridge Univ. Press",
	address       = "Cambridge",
	year          = "2005",
	url           = "https://cds.cern.ch/record/826125",
}

@book{Coleman.2015,
	title = "Introduction to Many-Body Physics",
	author = "Piers Coleman",
	year = "2015",
	month = nov,
	day = "26",
	doi = "10.1017/CBO9781139020916",
	isbn = "978-0521864886",
	publisher = "Cambridge University Press",
}

@article{deLaTorre2021,
	author  = {de la Torre, Alberto and Kennes, Dante M. and
	Claassen, Martin and Gerber, Simon and
	McIver, James W. and Sentef, Michael A.},
	title   = {Colloquium: Nonthermal pathways to ultrafast control
	in quantum materials},
	journal = {Rev. Mod. Phys.},
	volume  = {93},
	number  = {4},
	pages   = {041002},
	year    = {2021},
	doi     = {10.1103/RevModPhys.93.041002},
	url     = {https://doi.org/10.1103/RevModPhys.93.041002}
}

@article{Lazarides2014,
	author  = {Lazarides, Achilleas and Das, Arnab and Moessner, Roderich},
	title   = {Equilibrium states of generic quantum systems
	subject to periodic driving},
	journal = {Phys. Rev. E},
	volume  = {90},
	number  = {1},
	pages   = {012110},
	year    = {2014},
	doi     = {10.1103/PhysRevE.90.012110}
}

@article{Basov2017,
	author  = {Basov, D. N. and Averitt, R. D. and Hsieh, D.},
	title   = {Towards properties on demand in quantum materials},
	journal = {Nat. Mater.},
	volume  = {16},
	number  = {11},
	pages   = {1077--1088},
	year    = {2017},
	doi     = {10.1038/nmat5017},
	url     = {https://doi.org/10.1038/nmat5017}
}

@article{Silin1965NonlinearPlasmaConductivity,
  author  = {Silin, V. P.},
  title   = {Nonlinear High-Frequency Plasma Conductivity},
  journal = {Sov. Phys. JETP},
  volume  = {20},
  pages   = {1510--1514},
  year    = {1965}
}

@techreport{Bethe1971InverseBremsstrahlung,
  author      = {Bethe, H. A.},
  title       = {Note on Inverse Bremsstrahlung in a Strong Electromagnetic Field},
  type        = {Report No.},
  number      = {LA-5031-MS},
  institution = {Los Alamos Scientific Laboratory},
  address     = {Los Alamos, New Mexico},
  month       = sep,
  year        = {1972}
}

@article{Cao2003InterbandImpactIonization,
  author  = {Cao, J. C.},
  title   = {Interband Impact Ionization and Nonlinear Absorption of Terahertz Radiation in Semiconductor Heterostructures},
  journal = {Phys. Rev. Lett.},
  volume  = {91},
  pages   = {237401},
  year    = {2003},
  month   = {Dec},
  doi     = {10.1103/PhysRevLett.91.237401}
}

@article{Kroll1973StrongFieldScattering,
  author  = {Kroll, N. M. and Watson, K. M.},
  title   = {Charged-particle scattering in the presence of a strong electromagnetic wave},
  journal = {Phys. Rev. A},
  volume  = {8},
  pages   = {804--809},
  year    = {1973},
  month   = {Aug},
  doi     = {10.1103/PhysRevA.8.804}
}

@inproceedings{Kramers1950NonrelativisticQED,
  author    = {Kramers, Hendrik A.},
  title     = {Non-relativistic Quantum-Electrodynamics and Correspondence Principle},
  booktitle = {Rapports et Discussions du Huiti{\`e}me Conseil de Physique Solvay: Les Particules {\'E}l{\'e}mentaires},
  pages     = {241--265},
  publisher = {R. Stoops},
  address   = {Brussels},
  year      = {1950},
  note      = {Conference held in 1948}
}

@article{PhysRevLett.21.838,
  title = {Perturbation Method for Atoms in Intense Light Beams},
  author = {Henneberger, Walter C.},
  journal = {Phys. Rev. Lett.},
  volume = {21},
  issue = {12},
  pages = {838--841},
  numpages = {0},
  year = {1968},
  month = {Sep},
  publisher = {American Physical Society},
  doi = {10.1103/PhysRevLett.21.838},
  url = {https://link.aps.org/doi/10.1103/PhysRevLett.21.838}
}

@book{Mahan2000,
  author    = {Gerald D. Mahan},
  title     = {Many-Particle Physics},
  publisher = {Springer New York, NY},
  year      = {2000},
  edition   = {3},
  doi       = {10.1007/978-1-4757-5714-9},
  isbn      = {978-0-306-46338-9},
  url       = {https://link.springer.com/book/10.1007/978-1-4757-5714-9}
}

@article{sunCollectiveModesTerahertz2020,
  title = {Collective Modes and Terahertz Near-Field Response of Superconductors},
  author = {Sun, Zhiyuan and Fogler, M. M. and Basov, D. N. and Millis, Andrew J.},
  year = 2020,
  month = jun,
  journal = {Phys. Rev. Research},
  volume = {2},
  number = {2},
  pages = {023413},
  publisher = {American Physical Society},
  doi = {10.1103/PhysRevResearch.2.023413},
}

@article{Kibis_2014,
	doi = {10.1209/0295-5075/107/57003},
	url = {https://doi.org/10.1209/0295-5075/107/57003},
	year = {2014},
	month = {sep},
	publisher = {EDP Sciences, IOP Publishing and Società Italiana di Fisica},
	volume = {107},
	number = {5},
	pages = {57003},
	author = {Kibis, O. V.},
	title = {How to suppress the backscattering of conduction electrons?},
	journal = {EPL},
}

@article{PhysRevA.104.033117,
	title = {Strong-field approximation for high-order harmonic generation in infrared laser pulses in the accelerated {Kramers-Henneberger} frame},
	author = {Madsen, Lars Bojer},
	journal = {Phys. Rev. A},
	volume = {104},
	issue = {3},
	pages = {033117},
	numpages = {10},
	year = {2021},
	month = {Sep},
	publisher = {American Physical Society},
	doi = {10.1103/PhysRevA.104.033117},
	url = {https://link.aps.org/doi/10.1103/PhysRevA.104.033117}
}

@article{PhysRevB.32.1112,
	title = {Green's-function approach to nonlinear electronic transport for an electron-impurity-phonon system in a strong electric field},
	author = {Lei, X. L. and Ting, C. S.},
	journal = {Phys. Rev. B},
	volume = {32},
	issue = {2},
	pages = {1112--1132},
	numpages = {0},
	year = {1985},
	month = {Jul},
	publisher = {American Physical Society},
	doi = {10.1103/PhysRevB.32.1112},
	url = {https://link.aps.org/doi/10.1103/PhysRevB.32.1112}
}

@article{PhysRevB.72.075345,
	title = {Radiation-induced magnetotransport in high-mobility two-dimensional systems: Role of electron heating},
	author = {Lei, X. L. and Liu, S. Y.},
	journal = {Phys. Rev. B},
	volume = {72},
	issue = {7},
	pages = {075345},
	numpages = {10},
	year = {2005},
	month = {Aug},
	publisher = {American Physical Society},
	doi = {10.1103/PhysRevB.72.075345},
	url = {https://link.aps.org/doi/10.1103/PhysRevB.72.075345}
}

@article{PhysRevB.91.155312,
	title = {Transport properties of a two-dimensional electron gas dressed by light},
	author = {Morina, S. and Kibis, O. V. and Pervishko, A. A. and Shelykh, I. A.},
	journal = {Phys. Rev. B},
	volume = {91},
	issue = {15},
	pages = {155312},
	numpages = {6},
	year = {2015},
	month = {Apr},
	publisher = {American Physical Society},
	doi = {10.1103/PhysRevB.91.155312},
	url = {https://link.aps.org/doi/10.1103/PhysRevB.91.155312}
}

@article{PhysRevB.101.184204,
	title = {{Floquet-Drude} conductivity},
	author = {Wackerl, Martin and Wenk, Paul and Schliemann, John},
	journal = {Phys. Rev. B},
	volume = {101},
	issue = {18},
	pages = {184204},
	numpages = {16},
	year = {2020},
	month = {May},
	publisher = {American Physical Society},
	doi = {10.1103/PhysRevB.101.184204},
	url = {https://link.aps.org/doi/10.1103/PhysRevB.101.184204}
}

@article{PhysRevLett.91.226805,
	title = {Radiation-Induced Magnetoresistance Oscillation in a Two-Dimensional Electron Gas in {Faraday} Geometry},
	author = {Lei, X. L. and Liu, S. Y.},
	journal = {Phys. Rev. Lett.},
	volume = {91},
	issue = {22},
	pages = {226805},
	numpages = {4},
	year = {2003},
	month = {Nov},
	publisher = {American Physical Society},
	doi = {10.1103/PhysRevLett.91.226805},
	url = {https://link.aps.org/doi/10.1103/PhysRevLett.91.226805}
}

@article{PhysRevLett.91.086803,
	title = {Radiation-Induced Magnetoresistance Oscillations in a {2D} Electron Gas},
	author = {Durst, Adam C. and Sachdev, Subir and Read, N. and Girvin, S. M.},
	journal = {Phys. Rev. Lett.},
	volume = {91},
	issue = {8},
	pages = {086803},
	numpages = {4},
	year = {2003},
	month = {Aug},
	publisher = {American Physical Society},
	doi = {10.1103/PhysRevLett.91.086803},
	url = {https://link.aps.org/doi/10.1103/PhysRevLett.91.086803}
}

@article{PhysRevLett.99.206805,
	title = {Theory of Fractional Microwave-Induced Resistance Oscillations},
	author = {Dmitriev, I. A. and Mirlin, A. D. and Polyakov, D. G.},
	journal = {Phys. Rev. Lett.},
	volume = {99},
	issue = {20},
	pages = {206805},
	numpages = {4},
	year = {2007},
	month = {Nov},
	publisher = {American Physical Society},
	doi = {10.1103/PhysRevLett.99.206805},
	url = {https://link.aps.org/doi/10.1103/PhysRevLett.99.206805}
}

@article{OkaKitamura2019,
  author = {Oka, Takashi and Kitamura, Sota},
  title = {Floquet Engineering of Quantum Materials},
  journal = {Annu. Rev. Condens. Matter Phys.},
  volume = {10},
  pages = {387--408},
  year = {2019},
  doi = {10.1146/annurev-conmatphys-031218-013423}
}

@article{DAlessioRigol2014,
  author = {D'Alessio, Luca and Rigol, Marcos},
  title = {Long-time behavior of isolated periodically driven interacting lattice systems},
  journal = {Phys. Rev. X},
  volume = {4},
  pages = {041048},
  year = {2014},
  doi = {10.1103/PhysRevX.4.041048}
}

@article{Ponte2015,
  author = {Ponte, Pedro and Papi{\'c}, Z. and Huveneers, Fran{\c c}ois and Abanin, Dmitry A.},
  title = {Many-Body Localization in Periodically Driven Systems},
  journal = {Phys. Rev. Lett.},
  volume = {114},
  pages = {140401},
  year = {2015},
  doi = {10.1103/PhysRevLett.114.140401}
}

@article{Lazarides2015,
  author = {Lazarides, Achilleas and Das, Arnab and Moessner, Roderich},
  title = {Fate of Many-Body Localization under Periodic Driving},
  journal = {Phys. Rev. Lett.},
  volume = {115},
  pages = {030402},
  year = {2015},
  doi = {10.1103/PhysRevLett.115.030402}
}

@article{Bluvstein2021,
  author = {Bluvstein, D. and Omran, A. and Levine, H. and Keesling, A. and Semeghini, G. and Ebadi, S. and Wang, T. T. and Michailidis, A. A. and Maskara, N. and Ho, W. W. and Choi, S. and Serbyn, M. and Greiner, M. and Vuleti{\'c}, V. and Lukin, M. D.},
  title = {Controlling quantum many-body dynamics in driven {Rydberg} atom arrays},
  journal = {Science},
  volume = {371},
  pages = {1355--1359},
  year = {2021},
  doi = {10.1126/science.abg2530}
}

@article{Serbyn2021,
  author = {Serbyn, Maksym and Abanin, Dmitry A. and Papi{\'c}, Zlatko},
  title = {Quantum many-body scars and weak breaking of ergodicity},
  journal = {Nat. Phys.},
  volume = {17},
  pages = {675--685},
  year = {2021},
  doi = {10.1038/s41567-021-01230-2}
}

@article{Sala2020,
  author = {Sala, Pablo and Rakovszky, Tibor and Verresen, Ruben and Knap, Michael and Pollmann, Frank},
  title = {Ergodicity Breaking Arising from {Hilbert} Space Fragmentation in Dipole-Conserving {Hamiltonians}},
  journal = {Phys. Rev. X},
  volume = {10},
  pages = {011047},
  year = {2020},
  doi = {10.1103/PhysRevX.10.011047}
}

@article{Khemani2020,
  author = {Khemani, Vedika and Hermele, Michael and Nandkishore, Rahul},
  title = {Localization from {Hilbert} space shattering: From theory to physical realizations},
  journal = {Phys. Rev. B},
  volume = {101},
  pages = {174204},
  year = {2020},
  doi = {10.1103/PhysRevB.101.174204}
}

@article{DAAbanin2015,
  author = {Abanin, Dmitry A. and De Roeck, Wojciech and Huveneers, Fran{\c c}ois},
  title = {Exponentially Slow Heating in Periodically Driven Many-Body Systems},
  journal = {Phys. Rev. Lett.},
  volume = {115},
  pages = {256803},
  year = {2015},
  doi = {10.1103/PhysRevLett.115.256803}
}

@article{TMori2016,
  author = {Mori, Takashi and Kuwahara, Tomotaka and Saito, Keiji},
  title = {Rigorous Bound on Energy Absorption and Generic Relaxation in Periodically Driven Quantum Systems},
  journal = {Phys. Rev. Lett.},
  volume = {116},
  pages = {120401},
  year = {2016},
  doi = {10.1103/PhysRevLett.116.120401}
}

@article{ADas2010,
  author = {Das, Arnab},
  title = {Exotic freezing of response in a quantum many-body system},
  journal = {Phys. Rev. B},
  volume = {82},
  pages = {172402},
  year = {2010},
  doi = {10.1103/PhysRevB.82.172402}
}

@article{SBhattacharyya2012,
  author = {Bhattacharyya, Sirshendu and Das, Arnab and Dasgupta, Subinay},
  title = {Transverse {Ising} chain under periodic instantaneous quenches: Dynamical many-body freezing and emergence of slow solitary oscillations},
  journal = {Phys. Rev. B},
  volume = {86},
  pages = {054410},
  year = {2012},
  doi = {10.1103/PhysRevB.86.054410}
}

@article{AHaldar2018,
  author = {Haldar, Asmi and Moessner, Roderich and Das, Arnab},
  title = {Onset of {Floquet} thermalization},
  journal = {Phys. Rev. B},
  volume = {97},
  pages = {245122},
  year = {2018},
  doi = {10.1103/PhysRevB.97.245122}
}

@article{AHaldar2021,
  author = {Haldar, Asmi and Sen, Diptiman and Moessner, Roderich and Das, Arnab},
  title = {Dynamical Freezing and Scar Points in Strongly Driven {Floquet} Matter: Resonance vs Emergent Conservation Laws},
  journal = {Phys. Rev. X},
  volume = {11},
  pages = {021008},
  year = {2021},
  doi = {10.1103/PhysRevX.11.021008}
}

@article{RMukherjee2026,
  author = {Mukherjee, Rohit and Guo, Haoyu and Chowdhury, Debanjan},
  title = {Floquet Thermalization via Instantons near Dynamical Freezing},
  journal = {Phys. Rev. X},
  volume = {16},
  pages = {011041},
  year = {2026},
  doi = {10.1103/4w5w-57my}
}

@article{HGuo2025,
  author = {Guo, Haoyu and Mukherjee, Rohit and Chowdhury, Debanjan},
  title = {Dynamical Freezing in Exactly Solvable Models of Driven Chaotic Quantum Dots},
  journal = {Phys. Rev. Lett.},
  volume = {134},
  pages = {226501},
  year = {2025},
  doi = {10.1103/ggk3-6cf8}
}

@misc{AHaldar2024,
  author = {Haldar, Asmi and Das, Anirban and Chaudhuri, Sagnik and Staszewski, Luke and Wietek, Alexander and Pollmann, Frank and Moessner, Roderich and Das, Arnab},
  title = {Dynamical freezing in the thermodynamic limit: The strongly driven ensemble},
  year = {2024},
  eprint = {2410.11050},
  archivePrefix = {arXiv},
  doi = {10.48550/arXiv.2410.11050}
}

@article{RMukherjee2024,
  author = {Mukherjee, Rohit and Guo, Haoyu and Lewellen, Keiran and Chowdhury, Debanjan},
  title = {Arresting quantum chaos dynamically in transmon arrays},
  journal = {Newton},
  volume = {1},
  pages = {100011},
  year = {2025},
  doi = {10.1016/j.newton.2025.100011}
}

@article{KLewellen2026,
  author = {Lewellen, Keiran and Mukherjee, Rohit and Guo, Haoyu and Roy, Saswata and Fatemi, Valla and Chowdhury, Debanjan},
  title = {{Frozonium}: Freezing anharmonicity in {Floquet} superconducting circuits},
  journal = {Newton},
  volume = {2},
  pages = {100434},
  year = {2026},
  doi = {10.1016/j.newton.2026.100434}
}

@article{YNLuDynamicalN2026,
  author = {Lu, Ya-Nan and Yuan, Dong and Ma, Yixuan and Liu, Yan-Qing and Jiang, Si and Meng, Xiang-Qian and Xu, Yi-Jie and Chang, Xiu-Ying and Zu, Chong and Zhao, Hong-Zheng and Deng, Dong-Ling and Duan, Lu-Ming and Hou, Pan-Yu},
  title = {Dynamical freezing for magnetometry in an interacting spin ensemble},
  journal = {Nature},
  volume = {653},
  pages = {1027--1032},
  year = {2026},
  doi = {10.1038/s41586-026-10585-6}
}

@misc{MSarkarHarmonic2026,
	title={Harmonic Control of Dynamical Freezing in Programmable {Rydberg} Atom Arrays}, 
	author={Madhumita Sarkar and Ben Zindorf and Bhaskar Mukherjee and Sougato Bose and Roopayan Ghosh},
	year={2026},
	eprint={2511.09633},
	archivePrefix={arXiv},
	primaryClass={quant-ph},
	url={https://arxiv.org/abs/2511.09633}, 
}

@article{neumayrFermionLoopsLoop1998,
  title = {Fermion Loops, Loop Cancellation, and Density Correlations in Two-Dimensional {{Fermi}} Systems},
  author = {Neumayr, Arne and Metzner, Walter},
  year = 1998,
  month = dec,
  journal = {Phys. Rev. B},
  volume = {58},
  number = {23},
  pages = {15449--15459},
  publisher = {American Physical Society},
  doi = {10.1103/PhysRevB.58.15449},
}

@book{giamarchi2004quantum,
  author    = {Giamarchi, Thierry},
  title     = {Quantum Physics in One Dimension},
  publisher = {Clarendon Press},
  address   = {Oxford},
  year      = {2004},
  series    = {International Series of Monographs on Physics},
  volume    = {121},
  isbn      = {9780198525004},
  doi       = {10.1093/acprof:oso/9780198525004.001.0001}
}

@article{Yacoby1996Nonuniversal,
  author  = {Yacoby, A. and Stormer, H. L. and Wingreen, Ned S. and Pfeiffer, L. N. and Baldwin, K. W. and West, K. W.},
  title   = {Nonuniversal Conductance Quantization in Quantum Wires},
  journal = {Phys. Rev. Lett.},
  volume  = {77},
  number  = {22},
  pages   = {4612--4615},
  year    = {1996},
  doi     = {10.1103/PhysRevLett.77.4612}
}

@article{dePicciotto2001FourTerminal,
  author  = {de Picciotto, R. and Stormer, H. L. and Pfeiffer, L. N. and Baldwin, K. W. and West, K. W.},
  title   = {Four-terminal resistance of a ballistic quantum wire},
  journal = {Nature},
  volume  = {411},
  pages   = {51--54},
  year    = {2001},
  doi     = {10.1038/35075009}
}

@book{Abrikosov1988Fundamentals,
  author    = {Abrikosov, A. A.},
  title     = {Fundamentals of the Theory of Metals},
  publisher = {North-Holland},
  address   = {Amsterdam},
  year      = {1988},
  isbn      = {9780444870940}
}

@misc{HGuoFloquet2026,
  title = {Floquet {Quasiparticle} {Poisoning} of {Frozonium}},
  url = {http://arxiv.org/abs/2608.12454},
  doi = {10.48550/arXiv.2608.12454},
  publisher = {arXiv},
  author = {Guo, Haoyu and Chowdhury, Debanjan},
  month = aug,
  year = {2026},
  note = {arXiv:2608.12454 [cond-mat.supr-con]},
}

@article{MKishmar2025,
  title = {Quasiparticle-induced decoherence of a driven superconducting qubit},
  author = {Kishmar, Mykola and Kurilovich, Pavel D. and Klots, Andrey and Connolly, Thomas and Aleiner, Igor L. and Kurilovich, Vladislav D.},
  journal = {Phys. Rev. Appl.},
  volume = {26},
  issue = {1},
  pages = {014091},
  numpages = {13},
  year = {2026},
  month = {Jul},
  publisher = {American Physical Society},
  doi = {10.1103/3q5z-tk7c},
  url = {https://link.aps.org/doi/10.1103/3q5z-tk7c}
}

@article{VMGenkinMultiphononSPJ1976,
	title = {Multiphonon absorption in thin superconducting films},
	volume = {43},
	url = {https://www.jetp.ras.ru/cgi-bin/r/index/e/43/6/p1210?a=list},
	number = {6},
	journal = {Sov. Phys. JETP},
	author = {Genkin, V. M.},
	year = {1976},
	pages = {1210},
}

@article{VMGenkinMultiphotonSJLTP1976,
	title = {Multiphoton absorption in ``dirty'' superconductors},
	volume = {2},
	issn = {0360-0335},
	url = {https://doi.org/10.1063/10.0029378},
	doi = {10.1063/10.0029378},
	number = {10},
	journal = {Sov. J. Low Temp. Phys.},
	author = {Genkin, V. M.},
	month = oct,
	year = {1976},
	pages = {612--615},
}

@article{Blakemore1982,
  author  = {Blakemore, J. S.},
  title   = {Semiconducting and other major properties of gallium arsenide},
  journal = {J. Appl. Phys.},
  volume  = {53},
  pages   = {R123--R181},
  year    = {1982},
  doi     = {10.1063/1.331665}
}

\clearpage
\appendix

\section{Higher order effects of disorder}
We now demonstrate that the dynamical freezing survives away from the weak disorder limit.

\subsection{Third and fourth order effects of disorder}
\label{appendix:higher_order}
In this appendix, we compute the heating power to third and fourth order in disorder strength, which for moderate disorder shows minor corrections to the lowest order (second order) result.

\begin{figure}[htbp]
	\centering
	\includegraphics[width=\linewidth]{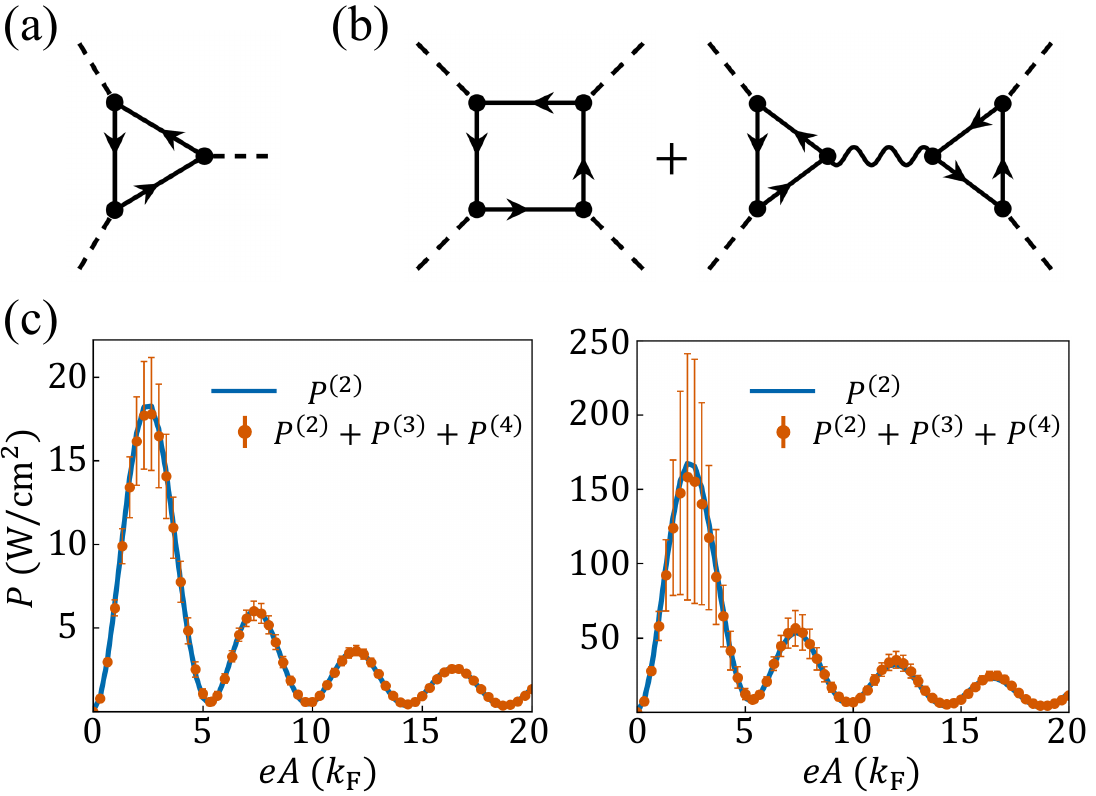}
	\caption{
		(a)(b) Feynman diagrams for higher order density-density response functions:  (a) $\chi_\text{RPA}^{(2)}$ and (b) $\chi_\text{RPA}^{(3)}$.
		The solid lines are electronic Green functions, while the dashed external legs are the dynamical disorder potentials in \equa{eqn:H'} screened by the RPA dielectric $\epsilon$.
		The wavy line is the Coulomb interaction screened by $\epsilon$.
		(c)
		The heating power up to $O(n_\text{imp}^2V_\text{imp}^4)$, meaning \equa{eqn:P} plus the diagrams in (a) and (b).
		Left:  The distance of the impurity layer (setback distance) is $d=30\,\text{nm}$ (same as \fig{fig:2DEG_device}), corresponding to $k_\text{F}l\approx2227$.
		Right: The setback distance is $d=20\,\text{nm}$ corresponding to $k_\text{F}l\approx768$.
	    The driving frequency is $\omega=2\varepsilon_\text{F}$.
		Other parameters are the same as those in \fig{fig:2DEG_device}.
		The error bars represent estimations of the standard error of the Monte Carlo sampling of the momentum integral.
	}
	\label{app-fig:higherorder}
\end{figure}

Considering an electron liquid driven by the net electric potential $\phi_{\rm tot}(Q_a)$ with components at various frequency-momenta  $Q_a=(q_a,\omega_a)$,
the net electronic density in response to  them is given by
\begin{equation}
	\rho(Q)=\sum_{r\ge1}\frac1{r!}\sum_{Q_1+\cdots+Q_r=Q}
	\chi_{0}^{(r)}(Q_1,\ldots,Q_r)
	\prod_a
	\phi_{\rm tot}(Q_a).
	\label{app-eqn:rho-tot}
\end{equation}
Here $\chi_0^{(r)}$  is the bare $r$-th order density-density response function, which has analytical expressions  for a parabolic-band 2DEG~\cite{neumayrFermionLoopsLoop1998}.
Making use of the relation $\phi_\text{tot}=\phi_\text{ext}+V\rho[\phi_\text{tot}]$ where $V$ is the Coulomb kernel and $\phi_\text{ext}$ is the external potential (the dynamical disorder potential in \equa{eqn:H'}),
one obtains the RPA re-summed response functions (density response to the external potentials).
The $r=2,3$ results are
	\begin{align}
		\chi_\text{RPA}^{(2)}(Q_1,Q_2) =& \frac{\chi_0^{(2)}(Q_1,Q_2)}{\epsilon(Q_1)\epsilon(Q_2)\epsilon(Q_1+Q_2)}
	\end{align}
and
 \begin{align}
\chi_\text{RPA}^{(3)}&(Q_1,Q_2,Q_3) = \frac{1}{\epsilon(Q_1)\epsilon(Q_2)\epsilon(Q_3)\epsilon(Q_1+Q_2+Q_3)}
\notag \\
\Bigg[ & \chi_0^{(3)}(Q_1,Q_2,Q_3) +
\sum_{\{i,j,k\}=\{1,2,3\}}
\notag \\
&  \chi_0^{(2)}(Q_i,Q_j) \frac{V(Q_i+Q_j)}{\epsilon(Q_i+Q_j)}\chi_0^{(2)}(Q_i+Q_j,Q_k)
	\Bigg]
	\,.
\end{align}
The corresponding Feynman diagrams are shown in Figs.~\ref{app-fig:higherorder}(a)(b).
After obtaining $\rho(Q)$, the heating power is calculated by $P=\sum_{n,q} in\omega \rho(q,n\omega)\phi_\text{ext}(-q,-n\omega)=\sum_N P^{(N)}$ where
$P^{(N)}$ is the heating power at  the $N$-th order in the disorder strength.
We performed the numerical integrals and frequency summations to obtain the heating power up to $P^{(4)}$, as shown in Fig.~\ref{app-fig:higherorder}(c).
Note that the $P^{(4)}$ term contains a component of the heating power that grows linearly in time.
It arises from  paired diagrams where each pair of the four external legs is linked to an individual impurity vertex, contributing terms where two plasmon poles coincide.
Physically, because the dynamical disorder potential $V_i$ excites plasmons at $O(V_i^2)$, the plasmonic occupation increases linearly in time.
Their plasmonic field would combine with the dynamical disorder potential to yield a $O(V_i^4)$ heating power that grows linearly in time.
For an ultrafast pump pulse, this contribution is negligible  compared to the heating power that is instantaneous in the pump field, and is excluded in the numerics.

\subsection{Infinite order effects: time-dependent Hartree simulation}
\label{app:TDH}
In this appendix, we simulate the driven 2D disordered  electrons within the time-dependent Hartree  (TDH) approximation, and compute time-domain energy absorption which is  numerically exact in the disorder strength.

\begin{figure}[!t]
	\centering
	\includegraphics[width=1 \linewidth]{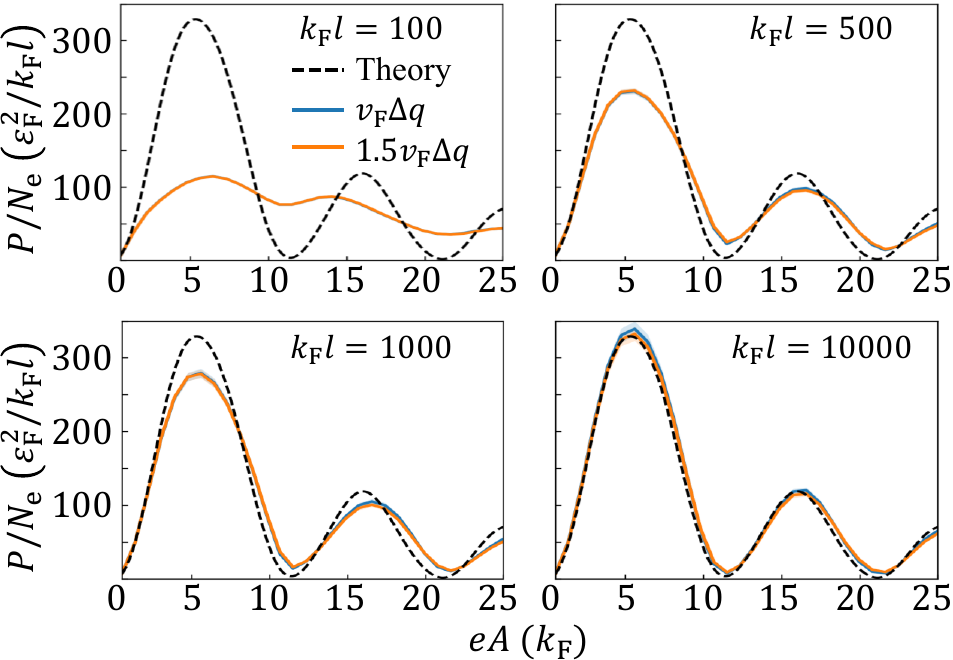}
	\caption{
       Heating power $P/N_{\text{e}}$ calculated from direct simulation of a 2D disordered electron gas containing $N_{\text{e}}=138$ electrons with periodic boundary conditions under circularly polarized light at the TDH level.
       Different panels correspond to different disorder strengths labeled by $k_\mathrm{F} l$.
       Dashed curves show the lowest order analytical result from \equa{eqn:P}, while  solid curves show the TDH results with the shaded bands indicating the standard error of the mean over 40 disorder realizations.
      The blue and orange curves are results after averaging the driving frequency over windows with halfwidths $v_\mathrm{F}\Delta q$ and  $1.5v_\mathrm{F}\Delta q$ around the central frequency $\omega=6\varepsilon_\mathrm{F}$, respectively, where $\Delta q=2\pi/L$ and $L$ is the system size.
         The Fermi momentum is $k_\mathrm{F}=1.5\times10^8\,\unit{m}^{-1}$, the effective mass is $m^*=0.063m_{\text{e}}$, the impurity setback distance is $d=k_\mathrm{F}^{-1}$, and  the background dielectric is set to unity.
	}
	\label{app-fig:TDH}
\end{figure}

The TDH results are shown in Fig.~\ref{app-fig:TDH}.
The system is discretized on a $117\times117$ grid with $N_{\text{e}}=138$ electrons.
For each calculation, we independently generate 40 disorder realizations using a Gaussian distribution with correlation function $Ce^{-2qd}/q^2$, where the prefactor $C$ is adjusted to get the target transport mean free path  $k_\text{F}l=k_\text{F} v_\text{F}/\gamma_{\text{tr}}$.
The finite size effect leads to discrete plasmon modes, making the absorbed power sensitive to the drive frequency.
For each disorder realization, to avoid  finite size artifacts, we therefore average over 19 drive frequencies in a window centered at $\omega=6\varepsilon_\text{F}$ using Gauss-Legendre quadrature.
At each frequency, we evolve the system for 15 drive periods and extract the absorbed heat from a linear fit to the total energy from the 5th to the 15th period,  avoiding the transient effect near time zero.
The numerical results display clear freezing minima for moderate disorder ($k_\text{F}l>500$).

\subsection{Plasmonic broadening}
\label{section:app-broadening}
The infinite order effects of the disorder potential may be roughly understood as a nonzero broadening of the plasmons.
For example, although the diagrams in \fig{app-fig:higherorder}(b) represent the $O(n_\text{imp}^2V_\text{imp}^4)$ heating power from the third order nonlinear density response function $\chi^{(3)}$, they may also be understood from \equa{eqn:P} with the linear density-density response function $\chi$ replaced by the effective one that includes corrections from the static and dynamical disorder potentials in \equa{eqn:H'}.
Specifically, in the first diagram of \fig{app-fig:higherorder}(b),
two dashed lines may be viewed as external legs representing the dynamical driving field that injects energy, while the other two lines bring corrections to the linear density-density response function $\chi$.

In the moving frame, the Hamiltonian is \equa{eqn:H'} and the plasmonic broadening has contributions from both the static and dynamical disorder terms therein.
Therefore, the drive brings corrections to the plasmonic damping rate compared to that in the un-driven system~\cite{Mermin1970}.
We start with the un-driven limit as a first approximation.
In the long wavelength regime, the plasmonic broadening $\Gamma(\omega)$ is simply half of the Drude scattering rate  in the optical conductivity at the plasmonic frequency~\cite{Ni2018}: $\Gamma(\omega)=\omega^2 \mathrm{Re}[\sigma]  m/(2ne^2)$,
while the latter could be computed from the $O(A^2)$ heating rate from \equa{eqn:P}.
This relation yields
\begin{equation}
	\Gamma(\omega)
	\approx
	-\frac{1}{2D}
	\frac{n_{\mathrm{imp}}}{nm\omega}
	\int\frac{d^D q}{(2\pi)^D}\,
	q^2\left|U_{q}\right|^2
	\operatorname{Im}\chi_{\mathrm{RPA}}(q,\omega).
	\label{eq:plasmon-linewidth-integral}
\end{equation}
In the low frequency limit, it reduces to half of the transport scattering rate:
\begin{align}
\frac{\gamma_{\text{tr}}}{2}
	& \approx
	\pi n_{\mathrm{imp}}  \sum_\vec{k}
	(1 - \cos \theta_{\vec{k}}) \left| \frac{U(\vec{k}-k_\text{F}\hat{x})}{\epsilon(\vec{k}-k_\text{F}\hat{x},0)} \right|^2
	\delta(\varepsilon_k-\mu)
\,.
\end{align}

In the driven case, the static disorder potential $U_q$ is suppressed to $J_0(eAq/m\omega)U_q$ in \equa{eqn:H'}, which  suppresses the plasmonic damping rate.
However, the drive  also introduces the dynamical impurity components $J_{N>1}$  in \equa{eqn:H'}, which should also contribute to $\Gamma$.
Nevertheless, the sum rule $\sum_{N=-\infty}^\infty J_N^2(x)=1$ says that the dynamical disorder strength shouldn't exceed the reduced weight of the static component.
Therefore, the plasmonic damping rate of the undriven system [\equa{eq:plasmon-linewidth-integral}] should be a reasonable approximation to that of the driven case.

\section{Separating ramp and plateau heating}
\label{section:app-pulse}
\begin{figure}[htbp]
	\centering
	\includegraphics[width=\linewidth]{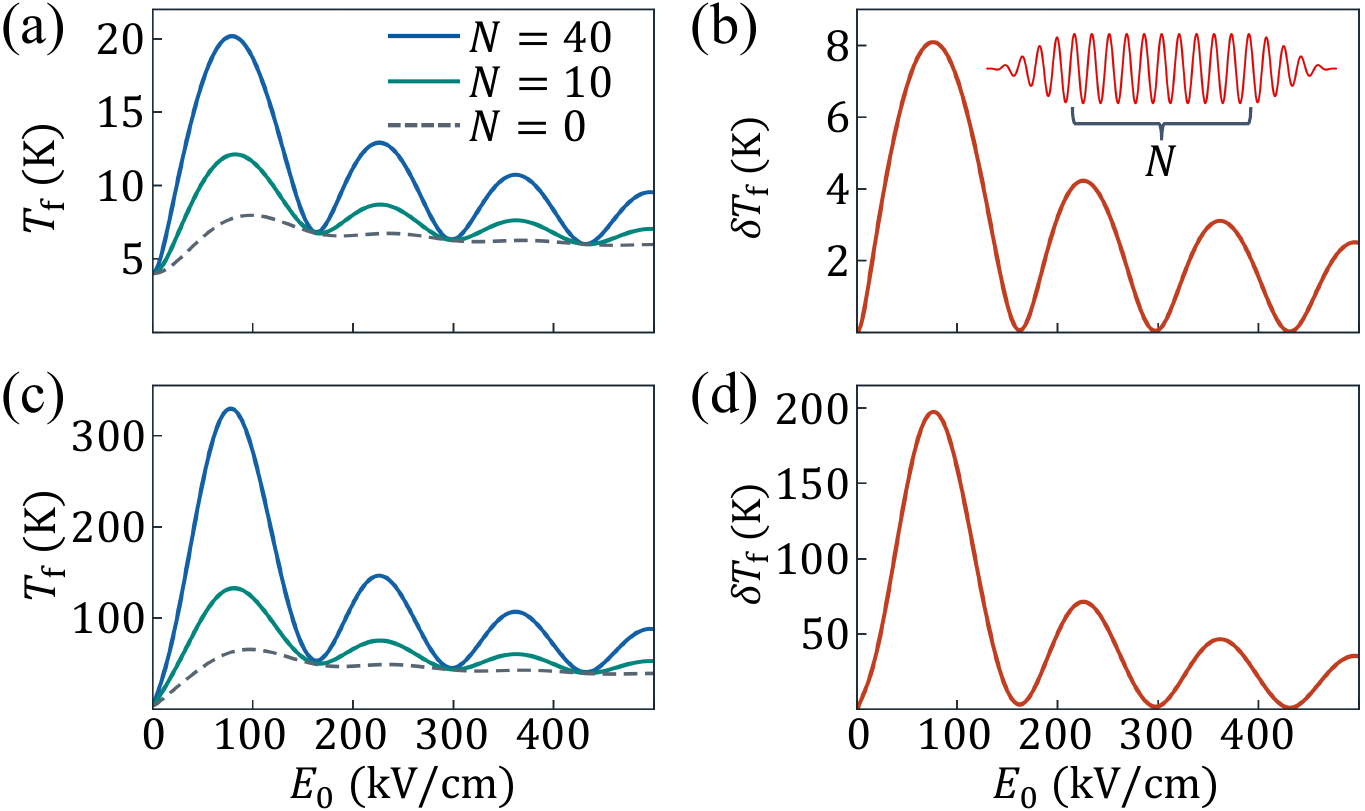}
	\caption{
		The final temperature of the 2DEG in \fig{fig:2DEG_device} after being pumped by a laser pulse [inset in (b)] with the central frequency $\omega=4.6 \unit{THz}$.
		The starting temperature is $4 \unit{K}$.
		(a) The dependence of the final electronic temperature $T_{\text{f}}$ on the driving field amplitude $E_0$.
		Different curves are results of pulses with different numbers ($N$) of plateau cycles.
		(b) The difference ($\delta T_{\text{f}}$) between the final temperatures after the $N=40$ and $N=10$ pulses in (a), showing dramatic freezing minima.
		The setback distance is $d=60\unit{nm}$ and we set $n_\text{imp}=n$ in the calculation.
		(c,d) Same as (a,b) but with a smaller setback distance of $d=30\unit{nm}$.
		The other parameters are the same as those in Fig.~\ref{fig:2DEG_device}(d).
	}
	\label{app-fig:ramp}
\end{figure}
To better connect to near term ultrafast experiments, we calculate the rise of electronic temperature due to a pump pulse that does not have a very long plateau of field amplitude.
We consider a circularly polarized pulse that has a ramp on/off stage that contains  5 cycles of electric field oscillations, and a plateau stage containing $N$ oscillations with the electric field amplitude $E_0$, as shown in the inset of \fig{app-fig:ramp}(b).
Its electric field profile is $\vec{E}(t)=C(t)(\hat{x}\cos \omega t + \hat{y}\sin \omega t)$ with the envelope function being
\begin{equation}
	C (t) = E_0 \left\{ \begin{array}{@{}ll@{}}
		\sin^2\left({\frac{\pi}{10} \frac{t}{T}}\right) & 0<t \leq 5T \\
		1 & 5T<t \leq (N+5)T \\
		\sin^2\left({\frac{\pi}{10} \frac{(N+10)T-t}{T}}\right) & (N+5)T<t<(N+10)T
	\end{array} \right. .
\end{equation}
The absorbed energy is calculated by integrating the heating power $P(C(t))$ at the instantaneous envelope amplitude:
\begin{align}
	W &= \int_0^{(N+10)T} dt\, P(C(t))
	\notag\\
	&= NTP(E_0) + 2 \int_0^{5T} dt\, P(C(t)).
	\label{app-eqn:pulse-energy}
\end{align}
Assuming that the heat has not yet been conducted to phonons, the resulting electronic temperatures are plotted in Figs.~\ref{app-fig:ramp}(a)(c).
Even when $E_0$ lies at a freezing minimum, both ramps sweep
through the absorption regime, which gives a smooth background heating.
Therefore, by subtracting the results of two pulses with different plateau lengths $N$,
one may  eliminate the background heating (the second term in Eq.~\eqref{app-eqn:pulse-energy}) and read out the actual heating power during the plateau stage with a constant driving amplitude, as shown in Figs.~\ref{app-fig:ramp}(b)(d).

\section{Understanding from destructive interference}
\label{appendix:destructive_interference}
In this appendix, we demonstrate the real space understanding of the dynamical freezing by destructive interference as a generic wave phenomenon.
We consider a local source moving along a circular orbit
$
    \mathbf a(t)=R(\cos\omega_0 t,\sin\omega_0 t)
$, which radiates waves in a two-dimensional plane.
For example, it could  be a floating object on water that moves  along a circular orbit and emits surface gravity waves.
Let $F(q)$ be the Fourier amplitude of the source as a function of the amplitude of the wave vector  $\mathbf{q}$.
At the $N$-th harmonic, the contributions from different points on the orbit add coherently. Averaging over one period $T=2\pi/\omega_0$ gives the source spectrum:
\begin{align}
S(\mathbf{q},\omega) &= \sum_N 2\pi\delta(\omega-N\omega_0) S_N(\mathbf q), \notag \\
S_N(\mathbf q)
&=\frac{F(q)}{T}\int_0^T dt\,
  e^{iN\omega_0t-i\mathbf q\cdot\mathbf a(t)} \notag \\
&=F(q)(-i)^N e^{iN\theta_q}J_N(qR),
\end{align}
where $q=|\mathbf q|$ and $\theta_q$ is the polar angle of $\mathbf q$. A zero of $J_N(qR)$ therefore gives exact cancellation of the contributions accumulated over the orbit.
Assuming the wave propagator
$
    G(q,\omega) = Z_q/(\omega-\omega_q+i0)
$
where $\omega_q$ is its frequency-momentum dispersion,
the radiated field $f(\mathbf r,\omega)$ is
\begin{align}
    f(\mathbf r,\omega) &= \sum_N 2\pi\delta(\omega-N\omega_0) e^{iN\theta_r} f_N(r),
  \notag \\
    f_N(r) &= \int \frac{q dq}{2\pi} F(q) J_{N}(qR) \frac{Z_{q}}{N\omega_{0}-\omega_{q}+i 0}  J_{N}(qr), \notag \\
    \mathrm{Im}\,f_{N}(r) &= -\frac{q_{N}}{2v_{N}}  Z_{q_{N}} F(q_N) J_{N}(q_{N}R)   J_{N}(q_{N}r) ,
    \label{app-eqn:radiation}
\end{align}
where $\theta_r$ is the direction of $\mathbf{r}$. Eq.~\eqref{app-eqn:radiation} shows that each harmonic at $N \omega_0$ selects the resonant wave vector $q_N$ satisfying $\omega_{q_N}=N\omega_0$ and has the group velocity $v_N$.
Because the radiation field must have  the asymptotic form $r^{-1/2}e^{iqr}$ at large radius, if its imaginary part [Eq.~\eqref{app-eqn:radiation}] vanishes, it implies a vanishing radiation field.
If the momentum $q_N$ meets the nodes of the Bessel function, the radiation with frequency $N\omega_0$ is absent because of complete destructive interference.

\section{Heating in a 1D electron liquid}
\label{section:app-1d-bosonization}
In this appendix, we show the derivation of the heating power of a 1D electron liquid.
A 1D parabolic band electron liquid in the presence of  disorder potential fits   into the description of Eqs.~(1)-(3) in the main text. Therefore,  the heating power at the leading order in disorder could be calculated from \equa{eqn:P}, while the Luttinger liquid effect is packed into the density-density response function of the clean system.

\subsection{Density-density response of the Luttinger liquid}
If we ignore the broadening of the bosonic excitation [1D plasmon  described by $(\theta, \phi)$ field in \equa{eqn:Luttinger_H}],
the density-density response  of the Luttinger liquid in \equa{eqn:Luttinger_H} is
contributed by a single sharp mode:
\begin{equation}
	\Im\chi(q,\omega) \approx - Kq\delta(\omega-uq).
	\label{app-eqn:chi-linear}
\end{equation}
In the sharp-mode approximation, \equa{eqn:P} yields Eq.~\eqref{eqn:P_1D} in the main text.

We now discuss the broadening of the 1D plasmon arising from the nonzero curvature of the parabolic band electrons~\cite{Glazman.2006, Glazman.2012}, see \fig{app-fig:Luttinger-low-freq}(a).
Given the local density shift $\rho_r$ of a chiral branch $r=\text{R}/\text{L}$, the  local shift of fermionic kinetic energy  is
$
	E_r = \int_{0}^{2\pi\rho_r} \frac{dk}{2\pi} \left( v_{F}k + \frac{k^{2}}{2m} \right) = \pi v_{F} \rho_r^{2} + \frac{2\pi^{2}}{3m}  \rho_r^{3}
$.
The curvature results in the  $\rho_r^{3}$ term, which is the $h_3$ term in
 \equa{eqn:Luttinger_H}.
 This term brings broadening to the 1D plasmon.
To estimate the damping, one
defines the fields $\tilde{\phi}=\phi/\sqrt{ K }$ and $\tilde{\theta}= \sqrt{ K } \theta$ so that the free-bosonic Hamiltonian reads
$H_0 = \frac{u}{2\pi} \int dx \left[ (\nabla \tilde{\theta})^2  + (\nabla \tilde{\phi})^2 \right]$.
They are related to the corresponding fictitious density as
\begin{equation}
	\nabla \tilde{\phi}(x) = -\pi \left[ \tilde{\rho}_{\text{R}}(x) + \tilde{\rho}_{\text{L}}(x) \right] ,  \, \nabla \tilde{\theta}(x) = \pi \left[ \tilde{\rho}_{\text{R}}(x) - \tilde{\rho}_{\text{L}}(x) \right]
\,.
\end{equation}
The $\rho^3$ term  can be expressed using this relation as
\begin{equation}
	\rho_{\text{R}}^{3} + \rho_{\text{L}}^{3} = \frac{K^{2}+3}{4\sqrt{ K }} \left( \tilde{\rho}_{\text{R}}^{3} + \tilde{\rho}_{\text{L}}^{3} \right) + \frac{3}{4}\frac{K^{2}-1}{\sqrt{ K }} \left( \tilde{\rho}_{\text{R}}^{2}\tilde{\rho}_{\text{L}} + \tilde{\rho}_{\text{R}}\tilde{\rho}_{\text{L}}^{2} \right) .
\end{equation}
If one ignores the mixed terms $\tilde{\rho}_\text{R}^2\tilde{\rho}_\text{L}$ and $\tilde{\rho}_\text{L}^2\tilde{\rho}_\text{R}$, the total Hamiltonian becomes
\begin{equation}
	H \approx \sum_{r} \int dx \left[ \pi u \tilde{\rho}_{r}^{2} + \frac{2\pi^{2}}{3m_{*}} \tilde{\rho}_{r}^{3} \right] , \qquad \frac{m_{*}}{m} = \frac{4\sqrt{ K }}{K^{2}+3}.
\end{equation}
Therefore, in these new variables, the Luttinger liquid Hamiltonian can be understood as that of fictitious free fermions with the dispersion $\varepsilon_k=uk+k^2/2m_*$.
The density-density response may be  trivially calculated in this free fermion representation.
For right-moving fermions, one has
\begin{align}
	\Im\tilde{\chi}_\text{R}(q,\omega)
	\xrightarrow{T=0} -\frac{m_{*}}{2|q|} \Theta(\omega-\omega_{-}(q))\Theta(\omega_{+}(q)-\omega),
\end{align}
where $\omega_{\pm}(q) = uq \pm q^{2}/2m_{*}$ and $\Theta$ is the step function.
At positive frequency, the right-moving branch contributes only for $q>0$.
The total physical density-density response is given by
$
	\chi(q,\omega) = 2K [ \tilde{\chi}_\text{R}(q,\omega) + \tilde{\chi}_\text{L}(q,\omega) ]
$ considering the spin degeneracy, which yields
\begin{equation} \label{app-eqn:chi-tot}
	\Im\chi(q,\omega) = - \frac{Km_{*}}{q} \Theta \left( \frac{q^{2}}{2m_{*}} - \big| \omega- u q \big|  \right)
\,.
\end{equation}

\subsection{Heating power}
\subsubsection{Intermediate frequency regime: dynamical freezing}
In the intermediate frequency range of $ u/d \ll \omega \ll  \varepsilon_{\mathrm{F}}$, only the contribution from the first harmonic [$J_1$ in \equa{eqn:P}]  is important, so that the heating power displays freezing minima as shown in 	\fig{fig:Luttinger}.
We now calculate the residual heating power at the first freezing minimum $A=A_1$.
Retaining the plasmonic broadening in Eq.~\eqref{app-eqn:chi-tot}, the heating power is
\begin{align}
	P &= \frac{2Km_*\omega}{\pi}
	\int_{q_-}^{q_+}\frac{dq}{q}\,|V_\text{i}(q)|^2J_1^2\left( \frac{eAq}{m\omega} \right) , \\
    q_{\pm} &= \pm m_* \left( u - \sqrt{u^2 \mp 2\omega / m_*} \right) \notag .
\end{align}
Noting that $z_1\approx 3.83$ is the first zero of $J_1$ and $z_{\rm pk}\approx 1.84$ is its first maximum, we define the sharp first-harmonic peak heating power as
\begin{equation}
	P_{\rm peak}^{(0)}
	= \frac{2K}{\pi}  \left( \frac{\omega}{u} \right)^2 |V_\text{i}\left( \omega /u \right) |^2  J_1^2(z_{\rm pk}) .
	\label{app-eqn:1d-sharp-peak}
\end{equation}
Considering the small broadening $\delta q=\omega^2/(m_\ast u^3)$ of the plasmon, the heating power at the freezing point is nonzero.
For $(\omega/u)^2/m_*\ll\omega$, meaning $\omega \ll m_* u^2 \sim \varepsilon_{\mathrm{F}}$, this momentum interval is small,  and the disorder strength  is nearly constant across this  interval.
Expanding $J_1$ around $z_1$ as $J_1(z)\approx J_0(z_1)(z-z_1)$, one obtains
\begin{align}
	P(A_1) &\approx \frac{2Km_*u}{\pi} |V_\text{i}(\omega/u)|^2
	\int_{-\delta q/2}^{\delta q/2}
	dq\, J_0^2(z_1) \left( \frac{z_1uq}{\omega} \right)^2
\notag \\
    &= \frac{z_1^2K}{6\pi} \frac{\omega^4}{m_*^2u^6} |V_\text{i}(\omega/u)|^2  J_0^2(z_1)
\notag \\
&\approx 	\frac{z_1^2 J_0^2(z_1)}{12J_1^2(z_{\rm pk})}
\left( \frac{\omega}{m_*u^2} \right)^2
P_{\rm peak}^{(0)} ,
\end{align}
which renders \equa{eqn:PA1}.

\subsubsection{Low frequency regime: sharp jumps}
\begin{figure}[htbp]
	\centering
	\includegraphics[width=\linewidth]{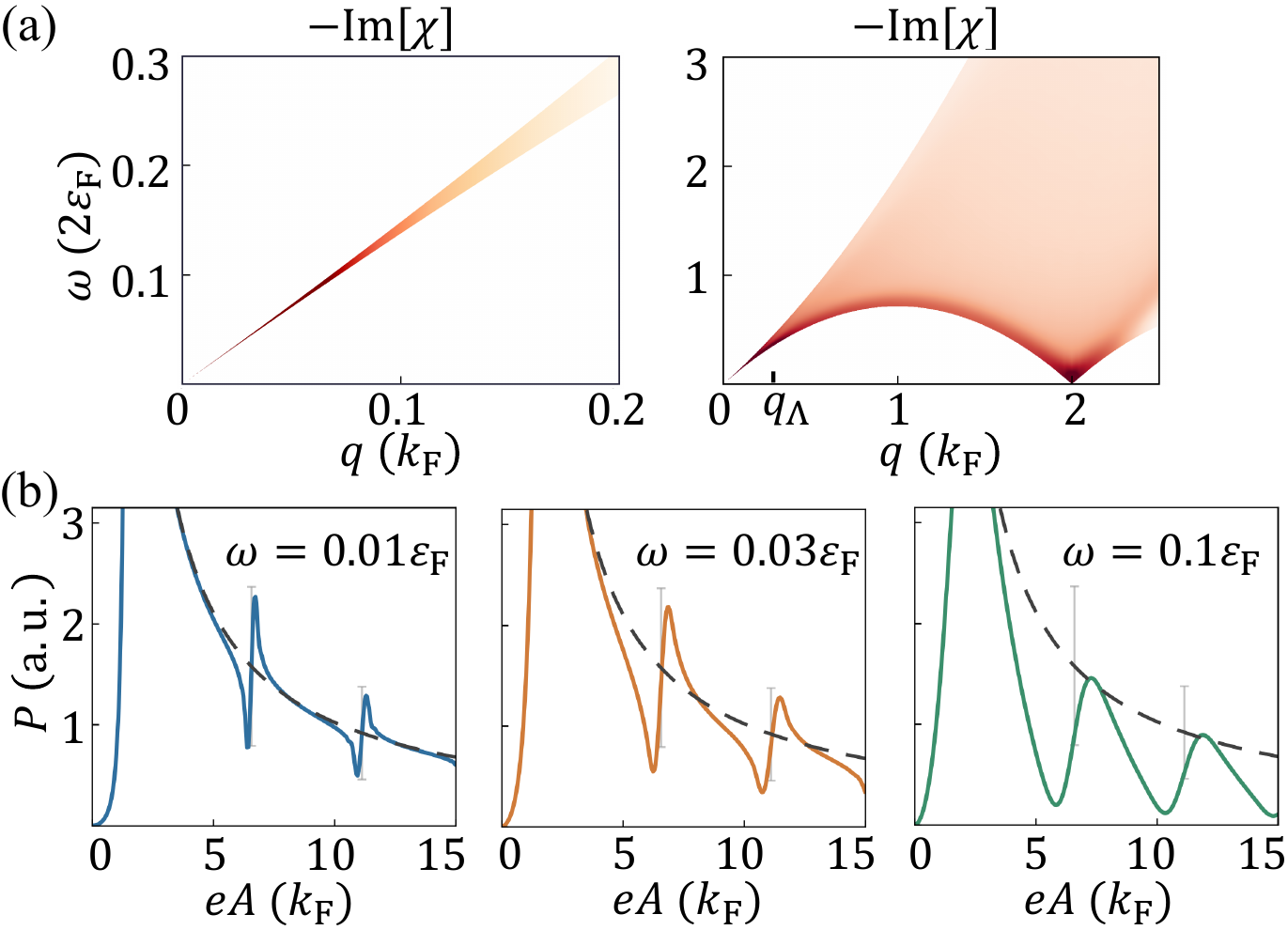}
	\caption{
		(a) Schematic excitation spectra of a Luttinger liquid in the density channel in low (left) and high (right) energy regimes.
		(b) Heating powers in Luttinger liquids in the low-frequency regime for three different frequencies.
		Solid curves are computed from \equa{eqn:P} and \equa{app-eqn:chi-tot}, while the dashed curves are given by Eq.~\eqref{app-eqn:central}.
		The vertical bars are the estimated heights of jumps from $P_\text{loc}/2$ to $3P_\text{loc}/2$.
	}
	\label{app-fig:Luttinger-low-freq}
\end{figure}

In the low frequency regime, $\omega \ll u/d$, multiple harmonics contribute to the heating power.
In this regime, one needs to perform the summation in \equa{eqn:P_1D}, which results in  \equa{eqn:P_jump} that displays sharp jumps of the heating power as the pump field is increased.
In the strong-field limit $eA\gg mu$, replacing the Bessel functions with their large-argument asymptotic forms, the heating power in the  sharp mode approximation  becomes
\begin{align}\label{eqn:P_low_freq}
	P &=  \frac{4K}{\pi^{2}}  \frac{m \omega^{2}}{eAu} n_{\text{imp}} \sum_{N\geqslant 1} N \left|U\left( \frac{N\omega}{u} \right)\right|^{2}  \!\cos^{2}\!\left( \frac{eAN}{m u} - \frac{N \pi}{2} - \frac{\pi}{4} \right) .
\end{align}
Making use of the asymptotic form  of the Coulomb disorder potential
\begin{align}\label{eqn:K_0}
	U(q) = 2e^2 K_0(qd) &\xrightarrow{qd\gg 1} \sqrt{2\pi} e^2 e^{-dq}/\sqrt{qd}
\end{align}
in the large distance limit, the summation in \equa{eqn:P_low_freq} yields
\begin{align}\label{eqn:P_jump_app}
	P &= \frac{4K}{\pi}  \frac{m n_{\text{imp}}e^{4}}{eAd}   \omega  \left( \frac{1}{e^{ \lambda }-1} - \frac{\sin(2\alpha)}{e^{ \lambda }+e^{ -\lambda }+2\cos(2\alpha) } \right) ,
	\notag \\
	\lambda &= \frac{2d\omega}{u} ,
	\qquad \alpha = \frac{eA}{m u} .
\end{align}
In the low frequency limit, one obtains Eq.~\eqref{eqn:P_jump} in the main text.
The numerical results in Fig.~\ref{app-fig:Luttinger-low-freq} verify the singular behavior near the jumps.
Note that approximating $K_{0}$ by its asymptotic form in \equa{eqn:K_0} brings an error of a factor of $2 /\pi$ to the smooth part (first term in \equa{eqn:P_jump_app}).

On the other hand, if one keeps the full $U$  in \equa{eqn:K_0} but replaces $\cos^2$  by its average value of $1/2$ in \equa{eqn:P_low_freq}, one obtains
\begin{align}
	P &= \frac{4K}{\pi^{2}}  \frac{mn_{\text{imp}}e^{4}u}{eAd^2}
	\,.
	\label{app-eqn:central}
\end{align}
This formula captures the smooth decaying trend of the heating power as $1/A$, as shown by the black dashed curves in \fig{app-fig:Luttinger-low-freq}.

\section{Phonon-induced heating in 2DEGs}
\label{section:app-phonon}
The Hamiltonian of a driven electron gas with electron-phonon interaction is
\begin{equation}
	H(t) = \sum_k \varepsilon_{k+eA(t)} c_k^\dagger c_k  + \sum_q \omega_q a_q^\dagger a_q + \sum_{q} g_q \rho_{-q} (a_q+a_{-q}^\dagger) .
	\label{eqn:H_ph}
\end{equation}
\begin{figure}[!t]
	\centering
	\includegraphics[width=0.65 \linewidth]{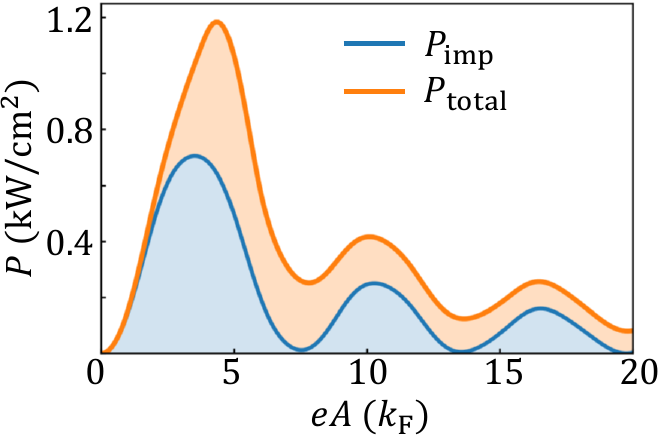}
	\caption{
		Heating power of a typical GaAs device by light considering only charged impurities (blue curve), and impurities plus acoustic phonons at zero temperature (orange curve).
		The width of the quantum well is $w=10\,\text{nm}$.
		The light frequency is $\omega=0.8\varepsilon_\text{F}$.
		The electron-phonon coupling parameters are taken as $D=\unit{7\,eV}$, $\rho=\unit{5320\, kg/m^3}$ and $c=\unit{4730\,m/s}$~\cite{Destefani2005}.
	   	The size of the Brillouin zone of GaAs is about $5.56 \times 10^7 \text{cm}^{-1} \approx 37 k_{\mathrm{F}}$.
		We use the momentum cutoff $q_{\Lambda}=10k_{\mathrm{F}}$ for phonons in the numerical calculation.
		Other parameters are the same as in Fig.~\ref{fig:2DEG_device}.
	}
	\label{app-fig:2Dphonon}
\end{figure}
Similar to the case with disorder potential, one may apply the Galilean transformation for electrons to obtain
\begin{align}
	H'(t) = & \sum_k \frac{k^2}{2m} c_k^\dagger c_k  + \sum_q \omega_q a_q^\dagger a_q +
\notag \\
	& \sum_{qN} g_q J_N\left(\frac{eA\cdot q}{m\omega}\right) e^{iN\omega t} \rho_{-q} (a_q+a_{-q}^\dagger) ,
	\label{eqn:H_ph'}
\end{align}
where the light field is converted to a dynamical electron-phonon coupling strength.
We consider the acoustic phonons and model the electron-phonon coupling by $g_q=iD|q|\sqrt{1/2\rho_m  \omega_q}$, where $D$, $\rho_m$ and $\omega_q=c|q|$ are the deformation potential parameter, the mass density of the material and the frequency of longitudinal acoustic phonons, respectively. In this case, $|g_q|^2=\gamma_{\text{ph}} |q| $ where $\gamma_{\text{ph}}$ is a constant.
The phonon induced heating power is  similar to Eq.~\eqref{eqn:P}:
\begin{equation}
	P = -2 \gamma_\text{ph} \sum_{N=1}^{\infty} N\omega \int \frac{d^3q}{(2\pi)^3} |q| J_N^2 \left(\frac{eA\cdot q}{m \omega}\right) \Im R(q,N\omega)
	\,.
	\label{eqn:Pph}
\end{equation}
Here $R(q,N\omega)$ is the response function defined with the electron-phonon coupling operator $\hat{O}_q=\rho_{-q} (a_q+a_{-q}^\dagger)$:
$
	R(q,\tau) = -\langle T \hat{O}_q(\tau) \hat{O}_{-q}(0) \rangle ,
$
where $T$ is the time-ordering symbol.
At zero temperature, it is related to $\chi$ as
\begin{align}
	\Im R(q,\omega) = & \Im\chi(q,\omega-\omega_q)\Theta(\omega-\omega_q)- \notag \\
	& \Im\chi(q,-\omega-\omega_q)\Theta(-\omega-\omega_q)
 \,.
	\label{eqn:ImR}
\end{align}
As the sound velocity is much smaller than the Fermi velocity, we neglect the $\omega_q$ in Eq.~\eqref{eqn:ImR} and replace $\Im R$ by $\Im\chi$.
Following the argument to be discussed in later sections, the heating power in the strong-field limit has  the same asymptotic behavior as the impurity case.

In a typical quantum well device, the 2DEG is coupled to the 3D phonons which live in the bulk.
The coupling Hamiltonian can be written as
\begin{equation}\label{eqn:H_e-ph}
	H_\text{e-ph} = \sum_{kqq_{z}} g_Q F(q_{z}) c^{\dagger}_{k+q}c_{k} (b_{Q}+b^{\dagger}_{-Q})
\end{equation}
where $Q=(q,q_z)$, $q/q_z$ is the in-plane/out-of-plane momentum,
and
$F(q_z) = \int dz \, \psi^*(z)\psi(z) e^{ -iq_z z }$ is the form factor of the quantum well wave function. For an infinite square potential well with width $w$, one has
\begin{equation}
	F(q_z) = \frac{8\pi^{2}\sin(q_zw /2)}{q_zw\left[ 4\pi^{2} - (q_zw)^{2} \right] } .
\end{equation}

Because the momentum cutoff of the phonons is much larger than the Fermi momentum, the heating power contributed by electron-phonon scattering  is dominated by the particle-hole continuum.
Therefore, the heating power contributed by phonons does not exhibit dynamical freezing under circularly polarized light.
Fig.~\ref{app-fig:2Dphonon} shows that  for a typical  GaAs  device,
the electron-phonon scattering contributes a relatively smooth background of heating, which tends to smear out the freezing minima.
With the parameters of \fig{fig:2DEG_device}, we find that the impurity contribution dominates over the phononic contribution for small setback distances $d<30 \unit{nm}$.
Fig.~\ref{app-fig:2Dphonon} shows the result with  $d=30 \unit{nm}$ (same as \fig{fig:2DEG_device}).
Experimentally, one may compare the heating at two different setback distances to subtract the common phonon background and recover the impurity induced freezing minima.

\section{Strong-field asymptotics of impurity-induced heating}
\label{section:app-asymptotic}

\begin{figure}[!t]
	\includegraphics[width=\linewidth]{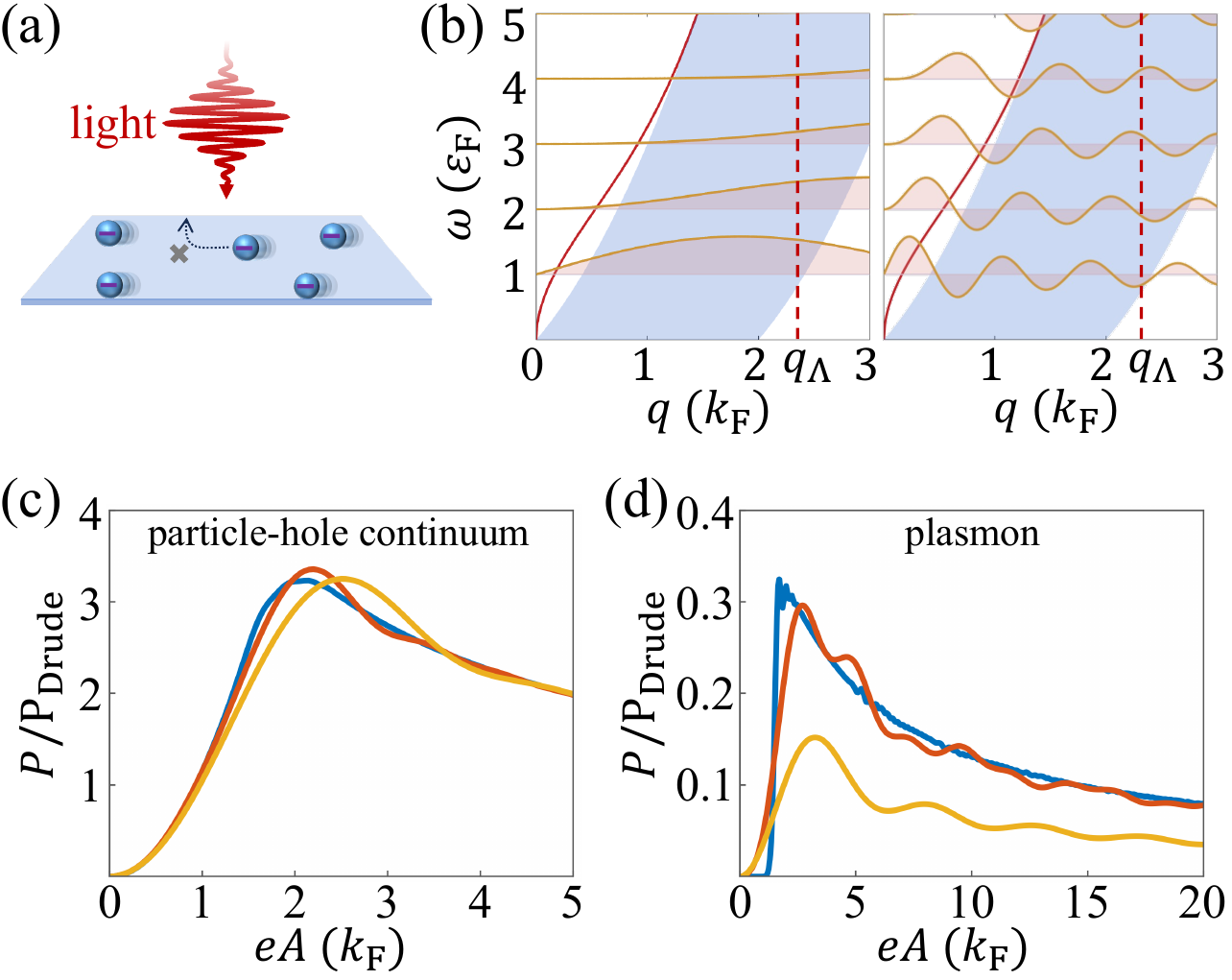}
	\caption{
		(a) Schematic of the 2DEG driven  by light in the presence of short-range impurities.
		(b) Visualization of the integrand in \eqref{eqn:P} for the heating power.
		The blue shaded region denotes the particle-hole continuum of the electron liquid, and the red curve is the plasmonic dispersion.
		The horizontal lines indicate different harmonics with
		the orange curves being the Bessel functions $J_N(eAq/m\omega)$ for
		$eA=k_{\mathrm{F}}$ (left) and $eA=5k_{\mathrm{F}}$ (right).
		(c,d) The heating power of the 2DEG under linearly polarized light contributed by the particle-hole continuum (c) and plasmons (d).
		The blue, red, and yellow curves are  for the light frequencies of $0.1\varepsilon_{\text{F}}$, $1.0\varepsilon_{\text{F}}$, and $2.5\varepsilon_{\text{F}}$,
		respectively.
		They are normalized to $P_\text{Drude}$, the heating power calculated with the linear Drude response at $eA=k_{\mathrm{F}}$ and $\omega=0.1\varepsilon_{\text{F}}$.
		The statically screened impurity potential is taken as the short range form: $n_\text{imp} |U_q / \epsilon(q)|^2=\Theta(q_{\Lambda}-|q|)\gamma$, where $q_{\Lambda}=3k_{\text{F}}$ and $\epsilon(q)$ is the static dielectric function of the 2DEG.
		The corresponding $U_q$ is used to compute the heating power.
		 Other parameters are the same as in Fig.~\ref{fig:2DEG_device}.
	}
	\label{fig:visualize}
\end{figure}

In this section, we analyze the strong-pump-field asymptotic behavior of the heating power induced by impurity scattering in two- and three-dimensional electron liquids for linearly and circularly polarized light.
In the following paragraph, we will cover the case of short range impurities, where the impurity momentum cutoff is large compared with $k_\text{F}$, see \fig{fig:visualize}(a). In this case, the contribution of continuum becomes comparable to or dominant over that of plasmons.
The dynamical freezing is no longer apparent, but the heating power is still suppressed in the strong-field limit.
For notational  simplicity, we suppress the background dielectric $\epsilon_{\text{s}}$ in the following.
The way it enters the results should be obvious.

There is a characteristic field scale $A_c$, beyond which the heating power begins to decay.
Note that the particle-hole excitation continuum in $\chi(q,N\omega)$ exists only for $N\omega<v_{\mathrm{F}}q+q^2/2m$. The Bessel weight $J_N \left(\frac{e \vec{A}\cdot\vec{q} }{m\omega} \right) $ begins to decrease when $eAq/m\omega\gtrsim N$, which gives
\begin{align}
	eA & \gtrsim \max_{\substack{\Im\chi(q,N\omega)\neq0 \\q<q_\Lambda}} \frac{mN\omega}{q} = \max_{q<q_\Lambda} \left( k_\text{F}+\frac{q}{2} \right) = k_\text{F} + \frac{q_\Lambda}{2} .
\end{align}
Therefore, an upper bound of the characteristic field scale is found as   $eA_c =k_{\mathrm{F}}+q_{\Lambda}/2$, beyond which the heating from all the harmonics $J_N$ in \equa{eqn:P} should be decaying, see \fig{fig:visualize}(b).

In the strong-field limit, the arguments of $J_N$ are very large, so that a large number of high-order harmonics contribute to the heating power.
We approximate $J_N(x)$ by
\begin{equation}
	J_N(x) \approx
	\left\{ \begin{array}{cc}
		0 & x<N \\
		\sqrt{\frac{2}{\pi x}} \cos\left(x-\frac{N\pi}{2}-\frac{\pi}{4} \right) & x>N
	\end{array} \right.
	\label{app-eqn:J_N}
\end{equation}
when $x,N>0$.
Other cases are obtained by the relation $J_{-N}(x)=J_N(-x)=(-1)^NJ_N(x)$. Since $J_N^2$ oscillates very fast in the integration, we replace $\cos^2$ by its average value $1/2$.
In the small frequency regime, replacing the summation over $N$ by integration, $\sum_N \to \omega^{-1} \int d\nu$, the heating power becomes
\begin{equation}\label{app-eqn:P1}
	P \approx -\frac{2mn_\text{imp}}{\pi e}  \int d\nu\, \nu
	\int_{e|\mathbf{A}\cdot\mathbf{q}|>m\nu}
	\frac{d^{D}q}{(2\pi)^{D}} \frac{ \left| U_{q}\right|^{2}}{|\mathbf{A}\cdot\mathbf{q}|}  \mathrm{Im}\, \chi(q,\nu) .
\end{equation}
Note that Eq.~\eqref{app-eqn:P1} is independent of light frequency $\omega$.
In the strong-field limit, the optical absorption is dominated by the high-energy response of the electron liquid, where the excitation continuum of $\mathrm{Im}\,\chi$
forms a ``thin'' shell with radius $q(\nu) \approx \sqrt{2m\nu}$ and thickness $2k_{\text{F}}$ with the spectral weight $\propto 1/q(\nu)$ in the momentum direction.
Therefore, one may approximate the radial momentum integration by
$
	\int dq\, F(q) \mathrm{Im}\,\chi(q,\nu) \sim \frac{1}{q(\nu)}F(q(\nu))
$.
After these approximations, the heating power becomes
\begin{equation}
	P \sim \frac{1}{A} \int^{2e^{2}A^{2} /m} d\nu\, \nu^{(D-1)/2} \left| U_{q(\nu)}\right|^{2} \left\langle \frac{1}{\left| \hat{e}_{A}\cdot \hat{e}_{q} \right| } \right\rangle ,
	\label{app-eqn:P-asymptotic}
\end{equation}
where $\hat{e}_A$ is the unit vector along the polarization direction ($\hat{x}$ for linear polarization, $\hat{x}+i\hat{y}$ for circular), $\hat{e}_q$ is the unit vector along $\mathbf{q}$, and $\langle \cdots \rangle$ means the average over the solid angle in the region $e|\mathbf{A}\cdot\mathbf{q}(\nu)|>m\nu$.
The results for different spatial dimensions and light polarizations are summarized in Table~\ref{app-tab:angular-average}.
For circularly polarized light, this angular average has no divergence and depends on $A$ smoothly, which renders a heating power that scales as $P\sim 1/A$ in the large pump field limit in 2D and 3D.
For linearly polarized light, the dependence of the angular average on $A$ is dominated by the logarithmic divergence, which makes the heating power behave as $(\ln A) / A$.

In the following, we discuss several limits where results can be made more quantitative.

\begin{table}[htbp]
	\caption{Expressions for $\left\langle 1/|e_A\cdot e_q|\right\rangle$.}
	\label{app-tab:angular-average}
	\begin{ruledtabular}
	\begin{tabular}{ccc}
		& Linear polarization
		& Circular polarization \\
		\colrule
		$D=3$
		& $\displaystyle \ln\frac{\sqrt{2}\,eA}{\sqrt{m\nu}}$
		& $\displaystyle \frac{\pi}{2}-\arcsin\!\left(\frac{\sqrt{m\nu}}{\sqrt{2}\,eA}\right)$ \\
		$D=2$
		& $\displaystyle \frac{2}{\pi}
		\ln\!
		\frac{1+\sqrt{1-\left(m\nu/eAq(\nu)\right)^2}}
		{m\nu/eAq(\nu)}
		$
		& $\displaystyle 1$ \\
	\end{tabular}
	\end{ruledtabular}
\end{table}

\subsection{Circular polarization in 2D systems}
In the low frequency and large driving field regime, the heating power of a 2DEG under circularly polarized light can be obtained more quantitatively.
Eq.~\ref{app-eqn:P1} is simplified to
\begin{align}\label{app-eqn:P_circular}
	P = -\frac{2}{\pi} \frac{n_{\text{imp}} m}{eA} \frac{1}{2\pi} \int dq\,   |U_q|^2 \int_0^{eAq/m} d\nu \, \nu  \Im\chi(q,\nu)
\end{align}
where we identify the  f-sum rule
$
\int_0^\infty d\nu\, \nu \Im \chi(q,\nu) = - \frac{\pi}{2}\frac{nq^2}{m}.
$
As long as $A$ is large enough, the frequency integral in \equa{app-eqn:P_circular} covers all the absorptions, giving
\begin{equation}
	P = \frac{n_{\text{imp}}n}{eA} \frac{1}{2\pi} \int   q^{2}dq  |U_q|^2 .
\end{equation}
For $U_q= e^{-qd} 2\pi e^2/q$ from Coulomb impurities, one obtains $P=\pi nn_\text{imp}e^3/Ad$.

Note that  in the long-wave limit, the sum rule is exhausted by the plasmons which implies that the heating power is dominated by the plasmon modes if the momentum cutoff $q_\Lambda$ is small.
Specifically, in the f-sum rule at momentum $q$, the proportion contributed by the particle-hole continuum  may be estimated as
$
- \frac{2m}{\pi n q^2} \int_0^{v_{\mathrm{F}}q} d\nu\, \nu \Im \chi(q,\nu)
\approx 1/(1+2q_\text{TF}/q)^2
\ll 1
$,
where $q_\text{TF} = 2me^2$ is the Thomas-Fermi momentum.

\subsection{Small cutoff limit}
If the momentum cutoff $q_\Lambda$ is small, then the heating power  comes mainly from the plasmon.
For positive frequencies, one has $\Im\chi_\text{RPA}(q,\omega) \approx -\pi Z_q \delta(\omega-\omega_q)$, where
\begin{equation}
	\omega_q \approx \left\{ \begin{array}{cc}
		\sqrt{\frac{2\pi ne^2q}{m}}     & \text{2D} \\
		\sqrt{\frac{4\pi ne^2}{m}}     & \text{3D}
	\end{array} \right. ,
	\,\,\,
	Z_q \approx \left\{ \begin{array}{cc}
		\frac{1}{2} \sqrt{\frac{n}{2\pi me^2}} q^{3/2}  & \text{2D} \\
		\frac{1}{4} \sqrt{\frac{n}{\pi me^2}} q^2 & \text{3D}
	\end{array} \right. ,
	\label{app-eqn:plasmon-peak}
\end{equation}
and $n$ is the particle density of electrons.
In this limit, \equa{app-eqn:P1} reduces to
\begin{align}
	P &\approx \left\{
	\begin{array}{cc}
		\frac{1}{2\pi^2} \frac{n n_{\text{imp}}}{eA}  \int_{e|\mathbf{A}\cdot\mathbf{q}|>m\omega_q} q^3dq |U_q|^2 \left< \frac{1}{|\hat{e}_A\cdot \hat{e}_q|} \right>  & D=3  \\
		\frac{1}{2\pi} \frac{n n_{\text{imp}}}{eA}  \int_{e|\mathbf{A}\cdot\mathbf{q}|>m\omega_q} q^2 dq |U_q|^2 \left< \frac{1}{|\hat{e}_A\cdot \hat{e}_q|} \right>  & D=2
	\end{array}
	\right.  .
	\label{app-eqn:plasmon-1}
\end{align}
If the disorder potential is the Coulomb potential from a remote impurity, then $U_q= e^{-qd} 2\pi e^2/q$. For circularly polarized light, the heating power is
\begin{align}
	P &\approx 2\pi \frac{n n_{\text{imp}}e^4}{eA}  \int_{eAq>m\omega_q} dq e^{-2qd} \approx \pi \frac{n n_{\text{imp}}e^4}{eAd}  ,
	\label{app-eqn:plasmon-2D-1}
\end{align}
consistent with the previous section.

\subsection{Dilute limit}
If the density of electrons $n$ is very small, it corresponds to the problem of a single electron moving in the disorder potential and driven by light.
In the limit, the density-density response reduces to
$	\Im\chi(q,\omega) \approx -\pi n [\delta(\omega-\epsilon_q) - \delta(\omega+\epsilon_q)]
$ and \equa{eqn:P} simplifies to
\begin{align}
	P = \frac{S_{D-1}  \omega m   n n_{\text{imp}}}{(2\pi)^{D-1}} \sum_{N=1}^{\infty} N  q_N^{D-2} |U_{q_N}|^2 \left< J_N^2 \left(\frac{e\mathbf{A}\cdot \mathbf{q}}{m \omega}\right) \right>_{q_N}  ,
	\label{app-eqn:P-dilute}
\end{align}
where $q_N=\sqrt{2mN\omega}$ and $S_{D-1}$ is the surface area of a $D-1$ dimensional sphere.
In 2D for the Coulomb impurity $U_q= e^{-qd} 2\pi e^2/q$ and circularly polarized light, the heating power is
\begin{align}
	P &\approx 2\pi^2 e^4  n n_{\text{imp}} \int_0^{2eA} \frac{qdq}{m\omega} e^{-2q d} \frac{m \omega}{\pi eAq} \approx \pi \frac{nn_\text{imp}e^4}{eAd} ,
	\label{app-eqn:P-dilute-coulomb}
\end{align}
which recovers \equa{app-eqn:plasmon-2D-1}.

\section{Heating in electron-hole bilayers}
\label{section:app-bilayer}

\begin{figure}[!t]
	\centering
	\includegraphics[width=0.9 \linewidth]{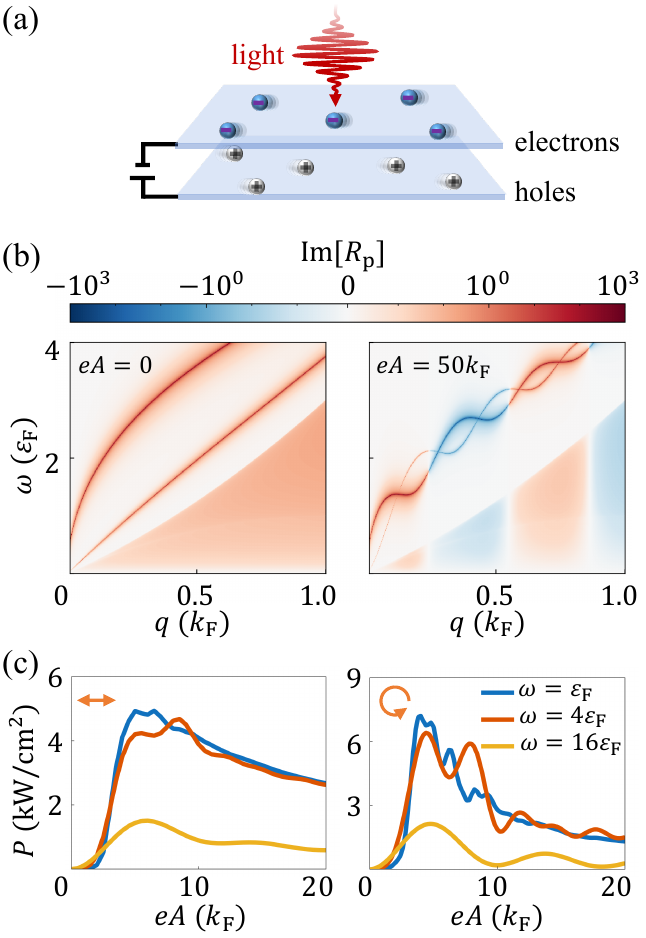}
	\caption{
		(a) Schematic of an electron-hole bilayer.
		(b) Left: the near-field reflection coefficient of the bilayer in equilibrium. Right: same as left but under the drive of linearly polarized light, showing Floquet plasmons.
		(c) The heating power under linearly (left) and circularly (right, showing periodic occurrence of suppressed heating) polarized light. The interlayer distance is $d=2/k_{\text{F}}$ and the background screening is set to be unity, while the other parameters are the same as those in Fig.~\ref{fig:2DEG_device}.
	}
	\label{fig:numerical_eh}
\end{figure}

In this section, we show that dynamical freezing and heating suppression occur as well for interaction-induced heating in clean electron-hole bilayers shown in \fig{fig:numerical_eh}(a).
Here Galilean invariance under a uniform electric field is broken by interlayer interaction.
Specifically, the electric field drives the electron fluid and hole fluid to move in opposite directions.
Electron-hole interaction leads to friction between their relative motion.
In their respective comoving frames, the interlayer interaction becomes time dependent and provides heating  even in the clean limit.
The electron-hole bilayer is described by the Hamiltonian
\begin{align}
	H &= \sum_{k} \left( \varepsilon^e_{\vec{k}+eA} c^{\dagger}_{k}c_{k}
	+ \varepsilon^h_{\vec{k}-eA} h^{\dagger}_{k} h_{k} \right)
	+ V_{\text{ee}} + V_{\text{hh}} + V_{\text{eh}} ,
	\label{eqn:H_eh}
\end{align}
where $c_k$ and $h_k$ are the annihilation operators of electrons and holes with dispersions $\varepsilon^{e}_{\vec{k}}=k^2/(2m_{\text{e}})$ and $\varepsilon^{h}_{\vec{k}}=k^2/(2m_{\text{h}})$, respectively.
$V_{\text{ee}}$, $V_{\text{hh}}$ and $V_{\text{eh}}$ are the electron-electron, hole-hole and electron-hole Coulomb interactions, respectively.
After transforming the electrons and holes to their respective rest frames through separate Galilean transformations,
only the electron-hole interaction acquires a time dependence:
\begin{align}\label{eqn:Veh}
	H'(t) &= \sum_{k} \varepsilon^e_{\vec{k}}  c^{\dagger}_{k}c_{k}
	+ \sum_{k} \varepsilon^{h}_{\vec{k}}
	h^{\dagger}_{k} h_{k}
 + V_{\text{ee}} + V_{\text{hh}} + V_{\text{eh}}'(t) ,
\notag	\\
	V_{\text{eh}}'(t) &= -\sum_{q;N} W_{q}
	J_{N}\left( \frac{e \vec{A}\cdot \vec{q}}{\mu \omega} \right)
	 e^{ - i N \omega t} \rho_{\text{e},q} \rho_{\text{h},-q} ,
\end{align}
where
$
\mu=m_{\text{e}} m_h/(m_{\text{e}}+m_h)
$
is the reduced mass,
$
	W_q=2\pi e^2 e^{-qd}/q
$
is the electron-hole interaction kernel,
and  the interlayer distance $d$  provides an effective momentum-space cutoff for it.
Here $\rho_{\text{e},q}$ and $\rho_{\text{h},q}$ are the density operators of electrons and holes, respectively.
Note that $V_\text{eh}'(t)$ has a static component proportional to $J_0[e\vec{A}\cdot \vec{q}/(\mu\omega)]W_q$, which is the interlayer coupling averaged over one driving period.
We absorb this static component into the unperturbed system, and treat the time-dependent components as the perturbation.
In the following, we compute the heating power to leading order in these time dependent perturbations, similar to the impurity-induced heating discussed in the main text.
For circularly polarized light, one simply replaces $\vec{A}\cdot\vec{q}$ by $Aq$, and we don't distinguish these two expressions in the following.

The heating power is related to the response function associated with the electron-hole interaction term:
$
\chi=	-\langle T \rho_{\text{e}}(q,\tau) \rho_{\text{h}}(-q,\tau)
	\rho_\text{e}(k,0)\rho_\text{h}(-k,0) \rangle .
$
To evaluate this response function, it is convenient to introduce the RPA effective action $S_\text{eff}[\rho_\text{e}, \rho_\text{h}]$ in terms of electron and hole densities in the imaginary time path integral representation of the system.
To derive it, we introduce an auxiliary scalar field $\rho$ by inserting the following identity into the path integral for the partition function:
\begin{align}
	1 = \int D[\rho]\delta(\rho-\bar{\psi}\psi)
	= \int D[\rho]D[\lambda] e^{i\lambda(\rho-\bar{\psi}\psi)},
	\label{app-eqn:identity}
\end{align}
where $\psi$ is the fermion field. We temporarily suppress the subscript $\text{e}/\text{h}$ in the following.
After integrating out the fermion field $\psi$, we obtain a
$\mathrm{Tr}\ln (G_0^{-1}-i\lambda)$ term in the effective action. Expanding it to second order in $\lambda$ gives
$\lambda(x)\chi_0(x,x')\lambda(x')/2$, where $\chi_0$ is the Lindhard function. Finally, integrating out $\lambda$ yields the effective action in terms of the density:
$
	S_\text{eff}[\rho]
	\approx - \frac{1}{2} \rho \chi_0^{-1} \rho
	+ \frac{1}{2}\rho V \rho
	= - \frac{1}{2} \rho \chi_\text{RPA}^{-1} \rho .
$
Performing this procedure for both electrons and holes, one obtains the coupled quadratic action between the electron and hole densities:
\begin{align}
	S_\text{eff}[\rho_\text{e}, \rho_\text{h}]
	= - \frac{1}{2}
	\begin{pmatrix}
		\rho_\text{e} & \rho_\text{h}
	\end{pmatrix}
	\begin{pmatrix}
		\chi_\text{e}^{-1} & J_{0}W \\
		J_{0}W & \chi_\text{h}^{-1}
	\end{pmatrix}
	\begin{pmatrix}
		\rho_\text{e} \\
		\rho_\text{h}
	\end{pmatrix} ,
	\label{app-eqn:effective-action}
\end{align}
where the momentum and imaginary frequency arguments are implicit,
$J_0 W$ is the shorthand for
$J_0[eA\cdot q/(\mu\omega)]W_q$,
and $\chi_\text{e/h}$ is the  RPA density-density response kernel in the isolated electron/hole layer.
The inverse of this kernel gives the density-density propagators:
\begin{align}\label{G_bilayer}
	G_\text{ee} &=- \langle T \rho_{\text{e},q}(\tau)\rho_{\text{e},-q}(0) \rangle= \frac{\chi_\text{e}}{\epsilon} ,
\notag\\
	G_\text{hh} &=- \langle T \rho_{\text{h},q}(\tau)\rho_{\text{h},-q}(0) \rangle = \frac{\chi_\text{h}}{\epsilon} ,
\notag \\
	G_\text{eh} &=- \langle T \rho_{\text{e},q}(\tau)\rho_{\text{h},-q}(0) \rangle= -\frac{J_0 W\chi_\text{e}\chi_\text{h}}{\epsilon} ,
\end{align}
where $	\epsilon \equiv 1 - J_0^2 W^2 \chi_\text{e}\chi_\text{h}$.

The response function is related to $G$ as $\chi=-G_\text{ee}(q,\tau)G_\text{hh}(q,\tau)-G_\text{eh}(q,\tau)G_\text{eh}(q,\tau)
\equiv G_\text{intra}(q,\tau)+G_\text{inter}(q,\tau)
$.
Plugging this $\chi$ into \equa{eqn:P}, one obtains
\begin{align}
	P
	=& \sum_{\vec q}\sum_{N=1}^\infty -2N\omega W_{q}^{2} \times
	\notag \\
    &
     \Bigg[
	J_{N}\left( \frac{e}{\mu \omega}q\cdot A \right)
	J_{-N}\left( - \frac{e}{\mu \omega} q\cdot A \right)
	\mathrm{Im}\,G_{\text{intra}}
	\notag \\
	& + J_{N}\left( \frac{e}{\mu \omega}q\cdot A \right)
	J_{-N}\left( \frac{e}{\mu \omega} q\cdot A \right)
	\mathrm{Im}\,G_{\text{inter}}
	\Bigg] .
\end{align}
From the property $J_N(-x)=J_{-N}(x)=(-1)^N J_N(x)$ of the Bessel functions, it is rewritten in terms of spectral functions as
\begin{align}
    P =& \sum_{\vec{q};N=1}^{\infty} N\omega
	W_{q}^{2} J_{N}^{2}\left( \frac{e}{\mu \omega}q\cdot A \right) \notag \\
    & \times \Big[ A_{\text{intra}}(q,N\omega)
	+ (-1)^{N} A_{\text{inter}}(q,N\omega) \Big] ,
	\label{eqn:P-bilayer}
\end{align}
\begin{align}
	A_{\text{intra}}(q,\omega)
	&= \int_0^\omega \frac{d\nu}{2\pi}
	A_{\text{ee}}(q, \nu)A_\text{hh}(q, \omega-\nu) ,
	\\
	A_{\text{inter}}(q,\omega)
	&= \int_0^\omega \frac{d\nu}{2\pi}
	A_{\text{eh}}(q, \nu)A_\text{eh}(q, \omega-\nu) ,
\end{align}
where $A_\text{ee}$, $A_\text{hh}$ and $A_\text{eh}$ are the  spectral functions of the (real frequency retarded) polarization functions
$G_\text{ee}$,
$G_\text{hh}$, and
$G_\text{eh}$ in \equa{G_bilayer}, respectively.

Eq.~\eqref{eqn:P-bilayer} is the heating power at the leading order in the dynamical terms of the interlayer interaction.
The numerical result is
shown in Fig.~\ref{fig:numerical_eh}(c).
For simplicity, we assume that $m_{\text{e}}=m_h$ and that the  electron and hole densities are the same.
For circularly polarized light, the heating power has an oscillating behavior and is strongly suppressed at certain driving amplitudes, similar to the case of impurity-induced heating.

Note that in \equa{eqn:Veh}, the static component [$J_0(eA\cdot q/(\mu\omega))W_q$] is modulated by the  drive, which  can change the plasmonic dispersion significantly, as shown by the near-field reflectivity $\mathrm{Im}[R_{\text{p}}]$ plotted in Fig.~\ref{fig:numerical_eh}(b).
In the absence of the driving field, the system has a symmetric plasmon mode that has square root dispersion, and an antisymmetric plasmon mode at lower frequency~\cite{sunCollectiveModesTerahertz2020}.
In the symmetric mode, the charge densities of the electron and hole layers oscillate in phase, so that the interlayer Coulomb interaction is repulsive and raises the mode frequency relative to  that of the monolayer.
In the antisymmetric mode, they oscillate out of phase, leading to an attractive effective interaction that lowers the frequency. When the carriers are driven by the external field, however, the charge modulations in the two layers are displaced relative to each other. For the symmetric mode, this displacement can align the positive charge in one layer with the negative charge in the other, making the time-averaged interlayer coupling attractive.
As a result, the two plasmonic branches cross each other repeatedly, giving rise to nodal lines in the momentum space, see the right panel of Fig.~\ref{fig:numerical_eh}(b).
Further, the near field reflectivity there is computed including the effects of dynamical interlayer couplings in \equa{eqn:Veh}.
The plasmonic branches shown there are actually  Floquet plasmons~\cite{huang2026floquetpolaritonsopticallydriven} in the driven bilayer, displaying regions of negative $\mathrm{Im}[R_{\text{p}}]$ that imply optical gain.

\end{document}